\DocumentMetadata{
    lang=en,
    pdfstandard=ua-2,
    tagging=off
}
\tagpdfsetup{
    table/header-rows={1},
    table/header-columns={1}
}

\documentclass[sigconf]{acmart}
\AtBeginDocument{%
  }

\usepackage{booktabs}
\usepackage{listings}
\usepackage{xcolor}
\usepackage{makecell}
\usepackage{multirow}
\usepackage{subcaption}
\usepackage{longtable}

\definecolor{promptbg}{rgb}{0.96, 0.96, 0.96}
\lstdefinestyle{promptstyle}{
    backgroundcolor=\color{promptbg},
    basicstyle=\scriptsize\ttfamily,       
    breaklines=true,                   
    captionpos=b,                      
    frame=single,                      
    rulecolor=\color{gray!30},         
    keepspaces=true,                   
    showstringspaces=false             
}

\AtBeginDocument{%
}

\copyrightyear{2027}
\acmYear{2027}
\setcopyright{cc}
\setcctype{by}
\acmConference[IUI '27]{32nd International Conference on Intelligent User Interfaces}{February 08--11, 2027}{Helsinki, Finland}
\acmBooktitle{32nd International Conference on Intelligent User Interfaces (IUI '27), February 08--11, 2027, Helsinki, Finland}
\acmDOI{10.1145/3817122.3872949}
\acmISBN{979-8-4007-2765-8/2027/02}

\begin{document}

\title{\textit{ProCon}: Visualizing Argument-Based Group Preferences for Decision Support}
\renewcommand{\shorttitle}{\textit{ProCon}: Visualizing Argument-Based Group Preferences for Decision Support}

\hypersetup{
    pdftitle={ProCon: Visualizing Argument-Based Group Preferences for Decision Support},
    pdfdisplaydoctitle=true
}

\author{Sebastian Lubos}
\affiliation{%
  \institution{Graz University of Technology}
  \city{Graz}
  \country{Austria}
}
\email{sebastian.lubos@tugraz.at}
\orcid{0000-0002-5024-3786}

\author{Alexander Felfernig}
\affiliation{%
  \institution{Graz University of Technology}
  \city{Graz}
  \country{Austria}
}
\email{alexander.felfernig@tugraz.at}
\orcid{0000-0003-0108-3146}

\author{Thi Ngoc Trang Tran}
\affiliation{%
  \institution{Graz University of Technology}
  \city{Graz}
  \country{Austria}
}
\email{trang.tran@tugraz.at}
\orcid{0000-0002-3550-8352}

\author{Viet-Man Le}
\orcid{0000-0001-5778-975X}
\affiliation{%
  \institution{Graz University of Technology}
  \city{Graz}
  \country{Austria}
}
\email{v.m.le@tugraz.at}

\author{Doris Suppan}
\affiliation{%
  \institution{isn – innovation service network GmbH}
  \city{Graz}
  \country{Austria}
}
\email{doris.suppan@innovation.at}
\orcid{0009-0000-8647-1951}

\author{Reinhard Willfort}
\affiliation{%
  \institution{isn – innovation service network GmbH}
  \city{Graz}
  \country{Austria}
}
\email{reinhard.willfort@innovation.at}
\orcid{0009-0008-6410-0947}

\author{Ivan Dukic}
\affiliation{%
  \institution{Morgendigital GmbH}
  \city{Innsbruck}
  \country{Austria}
}
\email{ivan@morgendigital.com}
\orcid{0009-0004-8596-0015}

\author{Jeremias Fuchs}
\affiliation{%
  \institution{Morgendigital GmbH}
  \city{Innsbruck}
  \country{Austria}
}
\email{jerry@morgendigital.com}
\orcid{0009-0002-5907-5173}

\renewcommand{\shortauthors}{Lubos et al.}


\begin{abstract}
Group decisions in public and organizational settings often rely on input from multiple stakeholders, who express support or opposition to a suggested solution by articulating reasons, concerns, and evidence in free text. These stakeholders form a \emph{group} whose preferences must be understood and addressed by decision-makers. While traditional preference aggregation methods combine votes into collective outcomes, they offer limited support for understanding detailed preference structures prior to decision-making. In practice, similar positions, for example, opposing a suggested solution, may stem from fundamentally different underlying concerns. Without insight into these aspects, decision-makers may overlook opportunities to adapt proposals to better accommodate diverse preferences. To address these aspects, we introduce \emph{ProCon}, an interactive system that models, visualizes, and explains group preferences by analyzing raw stakeholder arguments. It explicitly highlights which aspects stakeholders agree or disagree on, and which minority positions exist, to help identify the \emph{hidden profile}. \emph{ProCon} uses \emph{large language models (LLMs)} to analyze group viewpoints and presents their preference structures in an interactive user interface without disclosing individual preference information. We demonstrate \emph{ProCon's} feasibility to support preference comprehension through a between-subjects user study.
\end{abstract}




\maketitle

\section{Introduction} \label{sec:introduction}
Group decisions in public and organizational contexts often rely on input from multiple stakeholders, including citizens and employees. For example, a company might ask its managers: \textit{Should employees be required to come to the office at least 3 days per week?} Alternatively, a city government might ask citizens: \textit{Should public transportation be free within the city?} While this input could be collected through explicit votes, free-text arguments usually include more nuanced opinions. These articulate a stance toward the suggested solution and provide reasons and concerns. As such decisions can strongly affect, for example, employee motivation or city budget planning, it is beneficial for decision-makers to understand and address the preferences of the stakeholders involved.

The volume of arguments that needs to be considered to fully comprehend the group’s preferences increases as the number of involved stakeholders grows, and manual analysis requires significant time. To address this, prior work on \emph{group decision support}~\cite{tran2024overview} has proposed computational approaches to support decision-making. One line of work builds on \emph{argumentation frameworks}~\cite{amgoud2009using,ganzer-ripoll2019combining}, which structure conflicting arguments and evaluate the acceptability of positions to derive rationally justified outcomes. These systems have been applied in civic and participatory settings, including public discourse on political issues~\cite{kriplean2012supporting}, the evaluation of urban design ideas~\cite{mahyar2018communitycrit}, and other topics where large-scale citizen feedback is desired~\cite{jasim2020towards,small2021polis}. While such frameworks can make complex and conflicting reasons transparent, they rely on abstract argument representations and are primarily used to evaluate, rank, or justify decision options. Reflecting group preferences is not their focus.

A second line of work is grounded in \emph{social choice theory}~\cite{chevaleyre2007short}, which provides formal principles for aggregating individual preferences into collective outcomes, such as rankings or majority decisions. These principles form the basis of many \emph{group recommender systems}~\cite{felfernig2024group,tintarev2022beyond}, which aggregate the preferences of group members to suggest solutions that balance competing priorities. While these aggregation-based approaches facilitate effective decision-making, they obscure the internal structure of group preferences. Explanations can improve understanding~\cite{tran2019towards}, although this benefit has not been consistently observed across studies~\cite{barile2023evaluating,waterschoot2025with}. Some approaches rely on \emph{argumentative explanations}, using explicit pro and con arguments for recommended items~\cite{naveed2018argumentation}. They can be extended to group recommender systems by combining argumentative representations with social-choice-based aggregation~\cite{vankuijk2023argumentative}, thereby explaining group recommendations in terms of shared and conflicting aspects of preference. Nevertheless, these explanation approaches primarily justify recommendations rather than reveal how group preferences are structured, for instance, which concerns dominate or which viewpoints conflict, independently of any particular decision~\cite{lubos2025towards}. 

This limitation becomes particularly visible in practice, where identical positions toward a proposed solution may stem from different underlying concerns. For example, some citizens may oppose free public transportation in the city for financial reasons, while others fear reduced quality of service. If decision-makers can distinguish between these concerns, they may adapt the proposal, for example, by providing citizens with more detailed information about the planned funding. Without insight into these underlying preference structures, decision-makers risk misinterpreting disagreement, overlooking minority positions, or missing opportunities to revise proposals to address a broader range of preferences. One challenge in these scenarios is to identify the \emph{hidden profile}~\cite{greitemeyer2003preference}, which describes a paradigm in group decision-making contexts where the best overall option is not obvious from the information each stakeholder initially holds. The optimal decision can only be found by actively combining the unique, unshared information of involved stakeholders to reveal their hidden dependencies. LLMs can help to reveal this hidden profile~\cite{li2026systematic}.

In this paper, we address this challenge by introducing an approach for group decision support that explains group preferences \emph{prior} to decision-making. Rather than recommending decisions, our approach describes the \emph{argument-based group preference model} that summarizes stance- and aspect-level preferences extracted from arguments. In line with social choice theory, it highlights where the group agrees or disagrees, and which minority positions are present. By revealing these structures, the approach supports informed reflection and enables decision-makers to adapt solutions before making decisions.

Our approach uses \emph{large language models (LLMs)}~\cite{lin2025how} to analyze anonymous free-text arguments from stakeholders who express their opinions on a proposal. These inputs are aggregated to highlight group preference structures without disclosing individual preference information. We implement this approach in \emph{ProCon}, an interactive application that analyzes argumentative input to visualize and explain group preferences. We report the results of a between-subjects user study that uses two simulated scenarios to evaluate the potential of \emph{ProCon} to support preference comprehension and improve the quality of decision-making processes.

The contributions of this paper are the following:
\begin{itemize}
    \item We introduce an \textit{argument-based group preference model} that explains the structure of group preferences prior to decision-making, based on free-text stakeholder arguments using social-choice-theory-inspired concepts such as consensus, disagreement, and minority positions.
    \item We present the \emph{ProCon} application, which demonstrates how LLMs can analyze argumentative input and generate interactive visualizations and explanations of group preferences.
    \item We report the results of a controlled between-subjects user study that evaluates the feasibility of our approach to support preference comprehension for decision-making.
\end{itemize}

The remainder of this paper is structured as follows: Section~\ref{sec:related-work} reviews related work. Section~\ref{sec:argument-group-preference-model} introduces our \textit{argument-based group preference model}, and Section~\ref{sec:procon} presents its implementation in \emph{ProCon}. Sections~\ref{sec:methodology} and~\ref{sec:results} describe the user study and its results. Section~\ref{sec:discussion} discusses practical implications and limitations before concluding in Section~\ref{sec:conclusions}.

\section{Related Work} \label{sec:related-work}

\subsection{Group Decision Support and Social Choice}
\emph{Social choice problems} describe situations in which multiple individuals must reach a joint decision among several options, for example, in elections or decisions about public goods~\cite{brandt2016introduction}. In these settings, individuals have preferences about the available options, which may be only partially or implicitly expressed. The \emph{social choice theory} provides formal principles for aggregating such individual preferences into collective outcomes, for example, through voting or resource allocation mechanisms~\cite{chevaleyre2007short}.

These principles form the foundation of many group decision support systems, such as \emph{group recommender systems}. These systems aim to support collective decisions by aggregating individual preferences in ways that balance diverse preferences, typically using social-choice-based aggregation strategies~\cite{barile2023evaluating, tran2024overview,felfernig2024group}. Common strategies include minimizing individual dissatisfaction (\emph{least misery}) or maximizing individual satisfaction (\emph{most pleasure})~\cite{masthoff2022group}.\footnote{Further group recommender aggregation strategies are summarized in~\cite{felfernig2024group}.} The effectiveness of chosen aggregation strategies with respect to the users' perception of fairness, consensus, and satisfaction depends on the specific \emph{group configuration}, i.e., the level of agreement and disagreement of opinions within the group~\cite{barile2023evaluating}. While these approaches are effective at producing group-level recommendations or decisions, they primarily focus on outcomes.

Recent work has explored how AI-based methods, particularly LLMs, can enhance outcome-oriented group decision support~\cite{lin2025how}. Conversational agents and chat-based systems have been proposed to elicit preferences, summarize discussions, identify conflicts, and recommend options in collaborative settings~\cite{delic2023charm,karahodza2025conceptual}. Other work investigates the use of LLMs as group recommender systems that apply social-choice-based aggregation strategies~\cite{waterschoot2025pitfalls}. While this work showed that LLMs can generate accurate group recommendations, they are sensitive to the formulation of the scenario and the input representations in the prompts. Complementary approaches include unstructured textual input as context for group decision support, for example, by using free-text contributions from group members to infer preferences and generate recommendations~\cite{feng2025group}, or by analyzing meeting transcripts to extract alternatives, summarize arguments, and recommend alternative options~\cite{lubos2025towards}. In such meeting-based scenarios, LLMs have been shown to accurately infer item rankings that align with the final group decisions~\cite{lubos2025assessing}.

While these approaches demonstrate the potential of LLMs for scalable and flexible group decision support, they largely treat group decision-making as a prediction or recommendation problem. As a result, they provide limited insight into how group preferences are internally structured prior to aggregation. In contrast, our work addresses the preceding step by describing the structure of group preferences themselves, to make consensus, disagreement, and minority positions explicitly visible before decisions are made.

\subsection{Argumentation-Based Decision Support}
Argumentation-based approaches have long been used to support group decision-making by structuring reasons, conflicts, and evidence. Formal argumentation frameworks provide abstract models for evaluating arguments and deriving justified decisions by assessing argument strength, conflicts, and acceptability~\cite{amgoud2009using}. Extensions of this work combine argumentation with social choice principles to aggregate arguments and opinions into collective outcomes~\cite{ganzer-ripoll2019combining}.

Beyond formal frameworks, several interactive systems apply argumentation to collaborative decision support. These systems allow stakeholders to contribute issues, alternatives, and pro or con arguments, often aggregating support and attack relations to highlight collectively endorsed or contested positions~\cite{arvapally2013collective,introne2014improving,kriplean2012supporting}. Related work in civic and participatory contexts focuses on engaging large groups in deliberation and idea evaluation through structured contributions and lightweight interactions~\cite{mahyar2018communitycrit,jasim2020towards,small2021polis}.

While these approaches demonstrate the value of argumentation for evaluating decisions or supporting deliberation, they typically aim to influence the decision process or determine justified outcomes. In contrast, our work does not evaluate arguments or shape deliberation, but focuses on explaining the resulting group preference structure, such as agreement, disagreement, polarization, and minority positions, as descriptive input for group decision support.

\subsection{Explaining Group Preferences}
\textit{Argumentative explanations} build on \textit{Toulmin's model of argumentation}~\cite{vanEemeren2014toulmin}, in which a claim (i.e., a statement to be justified) is evaluated through supporting and opposing arguments. In recommender systems, the \textit{claim} is that a certain item should be recommended, while arguments reflect user preferences. Such explanations provide a rationale for recommendations and can improve system acceptance~\cite{naveed2018argumentation}. To construct these arguments, individual preferences can be represented using item-aspect graphs that connect items (e.g., movies) via shared aspects (e.g., genres or actors). The connections between items and aspects are weighed according to individual preferences, reflecting whether an aspect supports, opposes, or has a neutral influence on recommending an item~\cite{rago2021argumentative}. This approach has been extended to group scenarios using social-choice-based aggregation strategies to generate group recommendations and their explanations~\cite{vankuijk2023argumentative}. Furthermore, argument-based explanations that explicitly present aggregated opinions (e.g., proportions of supporting and opposing viewpoints) have been perceived as more transparent and of higher quality than purely textual summaries~\cite{hernandez-bocanegra2020effects}, which indicates that users benefit from explanations that make collective stance distributions and disagreement explicit without requiring them to inspect individual reviews.

\textit{LLM-based explanations} provide new opportunities for explaining recommendations and supporting group decision-making. LLMs can generate post-hoc explanations (i.e., explanations already computed recommendations) that reflect individual user preferences and improve perceived transparency and user satisfaction~\cite{lubos2024llm}. Rather than replacing the underlying recommendation logic, LLMs are used to explain its outcomes. Beyond explaining recommendations, LLMs can support participatory decision-making by moderating online discussions~\cite{babatunde2025moderating}. For example, they can separate multiple ideas expressed in a single contribution, categorize them into solutions, metrics, and barriers, and classify arguments as supporting or opposing a proposal. This can improve the structure of discussions while addressing the scalability limitations of human moderation. Chiang et al.~\cite{chiang2024enhancing} explored how LLMs can intervene in group decision-making by generating argumentative counterpoints (e.g., devil's advocate explanations) to stimulate reflection and improve perceived decision quality. While these approaches focus on structuring or shaping discussions, our work explains the resulting group preference structure without influencing the discussion itself.

\textit{Social-choice-based explanations} address specific explanation goals of group recommender systems. Beyond general explanation goals such as effectiveness, efficiency, persuasiveness, satisfaction, scrutability, transparency, and trust~\cite{tintarev2022beyond}, explanations for groups aim to encourage fairness (considering all group members' preferences), consensus (agreement on a decision), and optimality (reaching an optimal or nearly optimal group decision)~\cite{felfernig2024explanations}. To address these goals, explanations can describe how individual preferences are aggregated into a group recommendation. Explanations of majority- and consensus-oriented aggregation strategies have been shown to significantly improve users' perceptions of group decisions~\cite{tran2019towards}. However, subsequent studies report mixed findings. While the performance of aggregation strategies depends heavily on the preference configuration of the group, textual explanations of these strategies do not necessarily improve perceived fairness, consensus, or satisfaction~\cite{barile2023evaluating}. Similarly, in scenarios involving minority preferences, neither textual nor visual explanations (bar charts) improved understanding compared to providing no explanations~\cite{waterschoot2025with}. Conflicting preferences can also lead users to evaluate recommendations differently for themselves and for the group. Explaining the aggregation strategy did not help users better understand how preferences were aggregated or whose preferences were undermined in favor of others~\cite{barile2026critical}.

Overall, explanations in group recommender systems predominantly aim to justify recommendations, trade-offs, or negotiation outcomes~\cite{lubos2025towardsllm}. This outcome-centric perspective has been argued to be insufficient for group decision support in the era of generative AI, and that richer forms of explanations that capture group dynamics and collective sense-making beyond static preference aggregation are needed~\cite{jannach2025rethinking}. Our approach addresses this gap by explaining the underlying structure of group preferences rather than justifying computed outcomes. Specifically, it aims to make consensus, disagreement, and minority positions explicit before a decision is made.

\section{Argument-based Group Preference Model} \label{sec:argument-group-preference-model}
We define an \emph{argument-based group preference model} to help decision-makers understand stakeholder viewpoints before making a decision, rather than to justify an existing decision. By making the structure of group preferences explicit, the model aims to help decision-makers adapt proposals to better address stakeholder needs. A \emph{proposal} refers to an explicit suggestion for which viewpoints are collected to make an informed decision (e.g., \textit{Should public transportation be free within the city?}). In this context, a \emph{stakeholder} is a person who is potentially affected by a proposal and expresses their viewpoint through free-text arguments. Depending on the setting, stakeholders may also be decision-makers (e.g., a citizen serving on a city government that decides on free public transportation). Since stakeholders may have different or even conflicting preferences regarding a proposal, we consider them collectively as a \emph{group}, following related work on \emph{group decision support}~\cite{tran2024overview}.

Our preference model captures both the stakeholders' overall stances toward a proposal and their preferences regarding specific aspects of it. These preferences are derived from free-text arguments and represented at the group level while keeping individual information hidden. Concretely, we suggest encoding group preferences in multiple dimensions, informed by social-choice concepts to reveal common ground, conflicts, and less frequent concerns:

\begin{itemize}
    \item \textbf{Overall Stance}: Distribution of overall opinions regarding the proposal expressed in the contributed arguments. Each argument is classified according to whether it expresses \emph{support}, \emph{opposition}, or a \emph{neutral} position toward the proposal. The neutral stance captures uncertainty or ambiguity (e.g., conditional views or mixed opinions).
    \item \textbf{Topic Aspects}: Factors mentioned in the contributed arguments (e.g., cost or quality of service) that provide a thematic structure for the expressed opinions. For each aspect, the model captures the distribution of opinions in terms of \emph{support}, \emph{opposition}, and \emph{neutral} positions. Aspect-level stances are independent of the overall stance toward the proposal, as a single argument may address multiple aspects with different stances. For example, a stakeholder may oppose free public transportation while supporting its potential to reduce traffic in the city center.
    \item \textbf{Consensus}: Aspects for which the contributed arguments express predominantly supporting or opposing opinions. Grouping these aspects together highlights where stakeholders share a common opinion. Typically, these aspects require less attention when adapting the proposal. The level of agreement is computed based on the difference between the total number of supporting and opposing aspect-level stances.
    \item \textbf{Disagreement}: Aspects for which the contributed arguments express conflicting opinions. Grouping these aspects together highlights where stakeholder preferences diverge and where adaptations to the proposal may require particular attention. The degree of \emph{polarization} (i.e., simultaneous strong supporting and opposing positions) indicates how controversially an aspect is discussed. It is computed based on the difference between the total number of supporting and opposing aspect-level stances.
    \item \textbf{Minority Positions}: Clearly articulated but infrequently mentioned aspects within the contributed arguments that may be obscured by majority-oriented aggregation strategies. Highlighting these aspects helps decision-makers identify less frequently expressed concerns and assess whether they warrant further consideration as they adapt the proposal.
\end{itemize}

To further help decision-makers understand stakeholder preferences in detail, the \emph{argument-based group preference model} includes natural language explanations that describe and contextualize the represented preferences. For this purpose, we include several types of explanations that focus on distinct aspects of preferences to support decision-makers in evaluating complex, nuanced preferences. Table~\ref{tab:explanation-types} summarizes these explanation types, their purpose, and illustrative examples as implemented in \emph{ProCon}.

\begin{table*}[htbp]
    \centering
    \caption{Explanation \emph{types} used to describe different structures of the \emph{argument-based group preference model}. The table includes a description of the explanation \emph{purpose} and \emph{examples} for the topic ``\textit{Should public transportation be free within the city?}''}
    \label{tab:explanation-types}
    \begin{tabular}{@{}p{1.8cm}p{5.7cm}p{9.6cm}@{}}
        \toprule
        \textbf{Type} & \textbf{Purpose} & \textbf{Example} \\
        \midrule
        \textbf{Stance\newline  explanation} & Summarize the overall support and opposition toward a proposal, including neutral positions, to describe the diversity of viewpoints. &  \textit{Regarding the proposal to make public transport free for all city residents, a plurality of participants express opposition to the idea. A substantial portion of participants supports the proposal, while a smaller group maintains a neutral stance. This indicates a diverse range of views among participants concerning the suggestion.} \\
        \textbf{Aspect\newline  explanation} & Explain the topic aspect to describe explicitly what stakeholders mean when referring to an explicit aspect of the proposal. & \textit{This aspect refers to the potential for free public transport to stimulate local economies by increasing foot traffic to businesses and encouraging greater spending, as residents have more disposable income and easier access to commercial areas.} \\
        \textbf{Consensus\newline  explanation} & Provide a summary of aspects with largely shared viewpoints to help decision-makers recognize common ground. & \textit{There is broad agreement that making public transport free would significantly improve mobility and accessibility for residents, particularly those with limited means, and could lead to a notable impact on travel behavior and modal shift away from private cars.} \\
        \textbf{Disagreement\newline  explanation} & Summarize aspects with differing opinions to highlight the need for reconsiderations of the proposal. & \textit{Participants disagree regarding the extent to which making public transport free would result in a "Reduced financial burden for residents". This point of contention is significant as the actual financial impact on households is a key factor in evaluating the proposal's overall benefit and equity for the city's population.} \\
        \textbf{Minority\newline explanation} & Highlight clearly articulated but less frequently mentioned viewpoints to ensure that marginal but potentially important concerns are not overlooked. & \textit{A minority of participants emphasize the importance of considering a broader scope of solutions and decision-making approaches beyond a simple yes/no, including an evaluation of the effectiveness and consistency of current transport policies. Additionally, they consider the proposal's potential to reduce environmental impact and advance climate goals.} \\
        \bottomrule
    \end{tabular}
\end{table*}

\section{ProCon: System Design and UI} \label{sec:procon}

\begin{figure*}
    \centering
    \includegraphics[width=0.9\linewidth,alt={Screenshot of the ProCon interface presenting a proposal to introduce a four-day, 32-hour workweek without salary reduction. Below the proposal question and contextual description is a free-text input field for anonymously contributing arguments and a submission button. The bottom section indicates that zero arguments have been submitted and that five arguments are required before the group preference analysis becomes available.}]{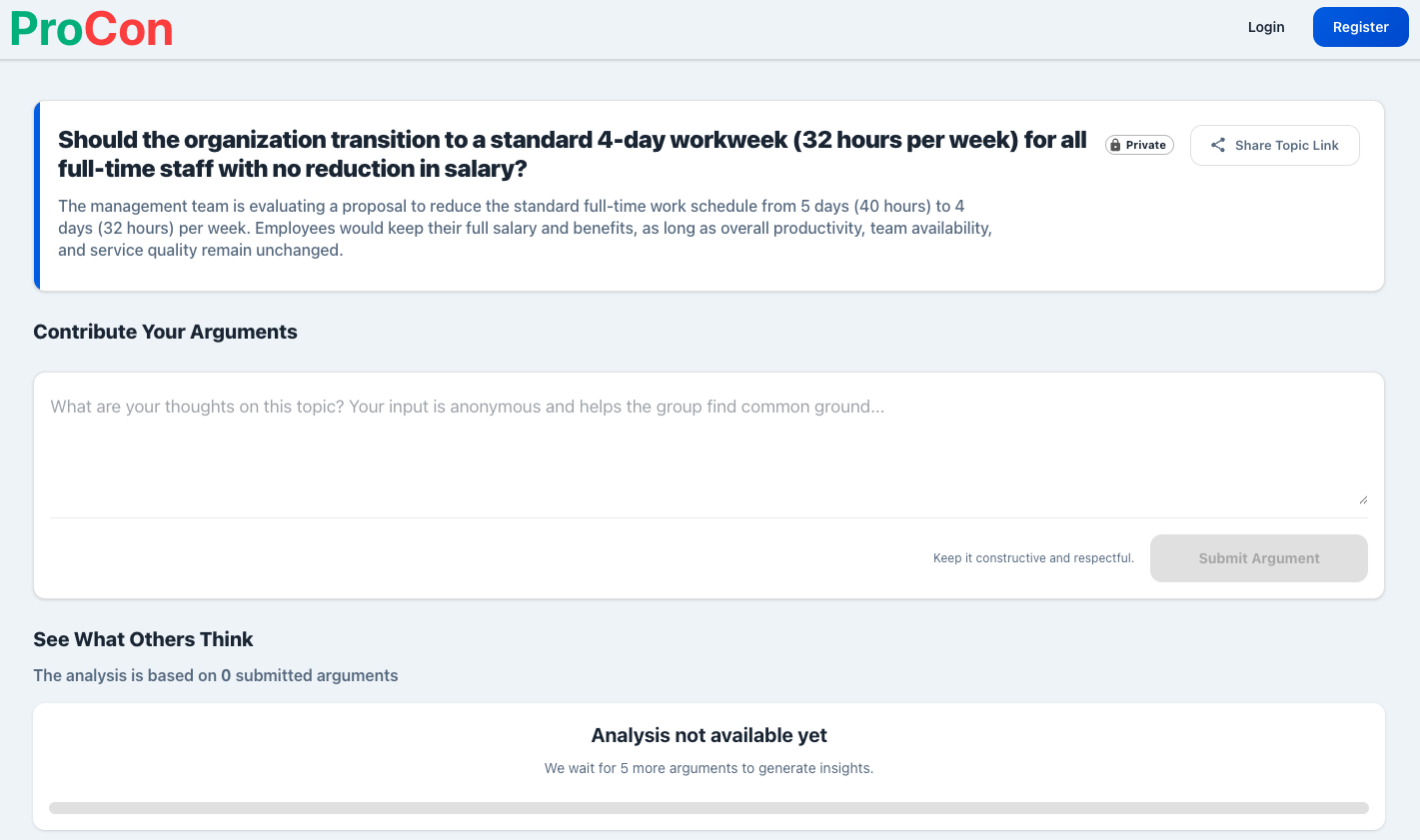}
    \caption{Screenshot of the \emph{ProCon} prototype showing the proposal's central question and contextual description. Stakeholders can contribute their viewpoints by submitting free-text arguments.}
    \label{fig:procon1}
    \Description{Screenshot of the ProCon interface presenting a proposal to introduce a four-day, 32-hour workweek without salary reduction. Below the proposal question and contextual description is a free-text input field for anonymously contributing arguments and a submission button. The bottom section indicates that zero arguments have been submitted and that five arguments are required before the group preference analysis becomes available.}
    
\end{figure*}

\emph{ProCon} transforms free-text stakeholder arguments for a proposal into structured group preferences using the model introduced in Section~\ref{sec:argument-group-preference-model}. Using free-text input rather than questionnaires or predefined scales allows stakeholders to express their viewpoints in an unconstrained and natural way. The system distinguishes two user roles: (\textit{i}) \emph{Decision-makers} create and share a \emph{proposal}, defined by a central question and additional contextual description, and (\textit{ii}) \emph{Contributors} submit their arguments anonymously to express their viewpoint. A screenshot of this part of the application is shown in Figure~\ref{fig:procon1}. The anonymous handling of arguments aims to obtain honest feedback without fearing consequences. Both roles can review the derived group preference model to understand the overall opinions. \emph{ProCon} supports two contribution variants: (\textit{i}) group preferences are only shown after argument submission, which prevents contributors from being biased by previously submitted arguments, or (\textit{ii}) group preferences are shown before argument submission, which allows incorporating the group knowledge.

The preference model continues to evolve as long as new stakeholder arguments are contributed. Submitted arguments are processed asynchronously and incrementally. For each submission, an LLM\footnote{In the current \textit{ProCon} prototype, we use \textit{gemini-3-6-flash}~\cite{google2026gemini} with the \textit{temperature} parameter set to $0.1$ and \textit{max\_tokens} set to 25000 for all LLM tasks. This model was chosen based on useful results with adequate runtime in preliminary tests on our controlled dataset (see Section~\ref{ssec:dataset}). Benchmarking different LLMs was out of scope in this work.} decides whether the argument is related to the proposal (to filter out nonsense submissions) and then classifies the overall stance of the argument toward the proposal (\textit{support}, \textit{oppose}, \textit{neutral}, or \textit{unknown} if undecidable). Additionally, it extracts the mentioned topic aspects and classifies the aspect-level stance for each. This aspect-level stance classification captures potentially opposing stances across different arguments. For example, the same aspect (e.g., effects on tourism) can be framed positively (e.g., attract more tourists) or negatively (e.g., overcrowded with tourists).

All subsequent steps operate on these derived annotations rather than raw input to preserve anonymity. The annotated aspects are integrated into an evolving taxonomy that reflects the content of the contributed arguments. The system uses LLM-based semantic matching for this purpose. An LLM compares each of the annotated aspects with the already defined aspects of the taxonomy to decide whether there is already an equivalent aspect. If this is the case, the description of the matched aspect is revised to reflect any new nuances provided in the argument. In any case, the aspect-level stance distribution is updated. Unmatched aspects are added as new topic aspects to the taxonomy. 

The aspects in this dynamically growing taxonomy are grouped into categories using configurable thresholds:\footnote{We used default thresholds to ensure realistic inclusion and categorization of aspects accounting for minority opinions while ignoring outliers. Other values might be more appropriate depending on the use cases and context. For example, a lower minority threshold to involve all arguments in small groups.} (\textit{i}) aspects below a minority threshold (default: 5.0\%) are hidden, (\textit{ii}) aspects between the minority and consideration thresholds (default: 10\%) are considered \emph{minority positions}, (\textit{iii}) aspects above the consideration threshold are considered \emph{consensus} if one stance exceeds a consensus threshold (default: 80\%), and (\textit{iv}) remaining aspects are considered \emph{disagreement} and the degree of polarization is indicated.

In the next step, the system generates and updates the textual explanations for each type in Table~\ref{tab:explanation-types} based on the overall stance distribution and categorized topic aspects. The group preference model is displayed in the UI once a sufficient number of arguments have been submitted (default: 5). 

\begin{figure*}
    \centering
    \includegraphics[width=0.9\linewidth,alt={Screenshot of the overall stance visualization based on 30 submitted arguments regarding the four-day workweek proposal. A horizontal stacked bar shows 60\% support in green, 10\% neutral positions in gray, and 30\% opposition in red. A textual explanation above the bar summarizes supporting viewpoints concerning employee well-being and productivity, opposing concerns regarding increased stress and operational challenges, and neutral positions emphasizing departmental needs and careful monitoring.}]{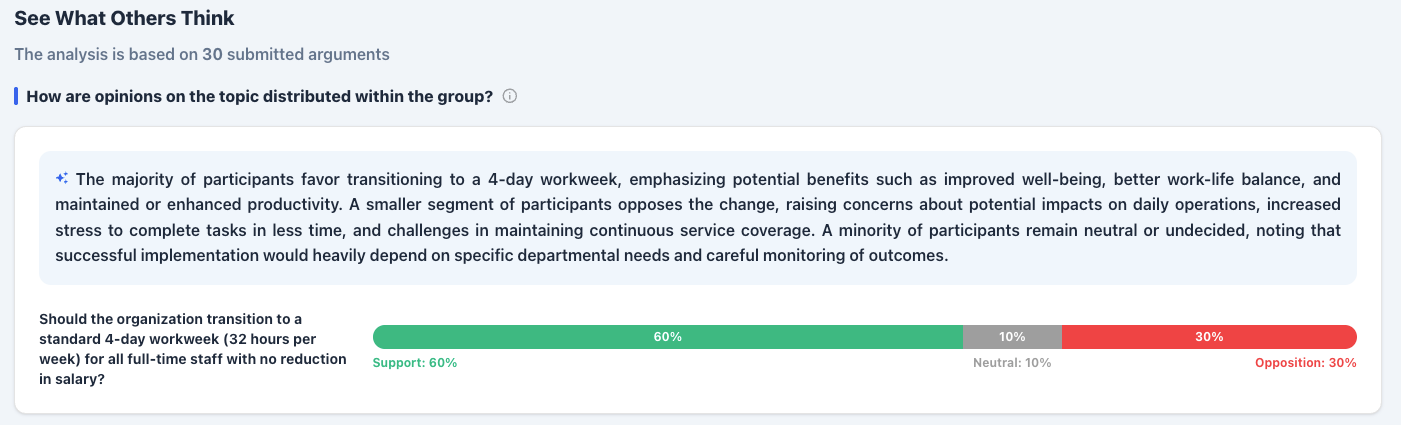}
    \caption{Screenshot of the \emph{ProCon} prototype showing the \emph{overall stance} distribution and its accompanying \emph{stance explanation}. This view provides an overview of the extent to which the contributed arguments express support, opposition, or neutral positions toward the proposal.}
    \label{fig:procon2}
    \Description{Screenshot of the overall stance visualization based on 30 submitted arguments regarding the four-day workweek proposal. A horizontal stacked bar shows 60\% support in green, 10\% neutral positions in gray, and 30\% opposition in red. A textual explanation above the bar summarizes supporting viewpoints concerning employee well-being and productivity, opposing concerns regarding increased stress and operational challenges, and neutral positions emphasizing departmental needs and careful monitoring.}
\end{figure*}

\begin{figure*}
    \centering
    \includegraphics[width=0.9\linewidth,alt={Screenshot of the ProCon interface displaying topic aspects in three vertically arranged, color-coded sections: broad consensus in blue, differing opinions in orange, and minority concerns in teal. Each section contains a textual summary on the left and expandable topic aspects on the right. Consensus aspects concern rest and recovery, daily efficiency, and reducing administrative tasks. Disagreement aspects concern daily work pressure and client responsiveness. Minority aspects concern part-time employment agreements, management of reduced working hours, and team coordination. The daily work pressure aspect is expanded, revealing a textual explanation and a horizontal stacked bar indicating 33\% agreement and 67\% disagreement. Badges indicate consensus levels, polarization, and the number of mentions, depending on the category.}]{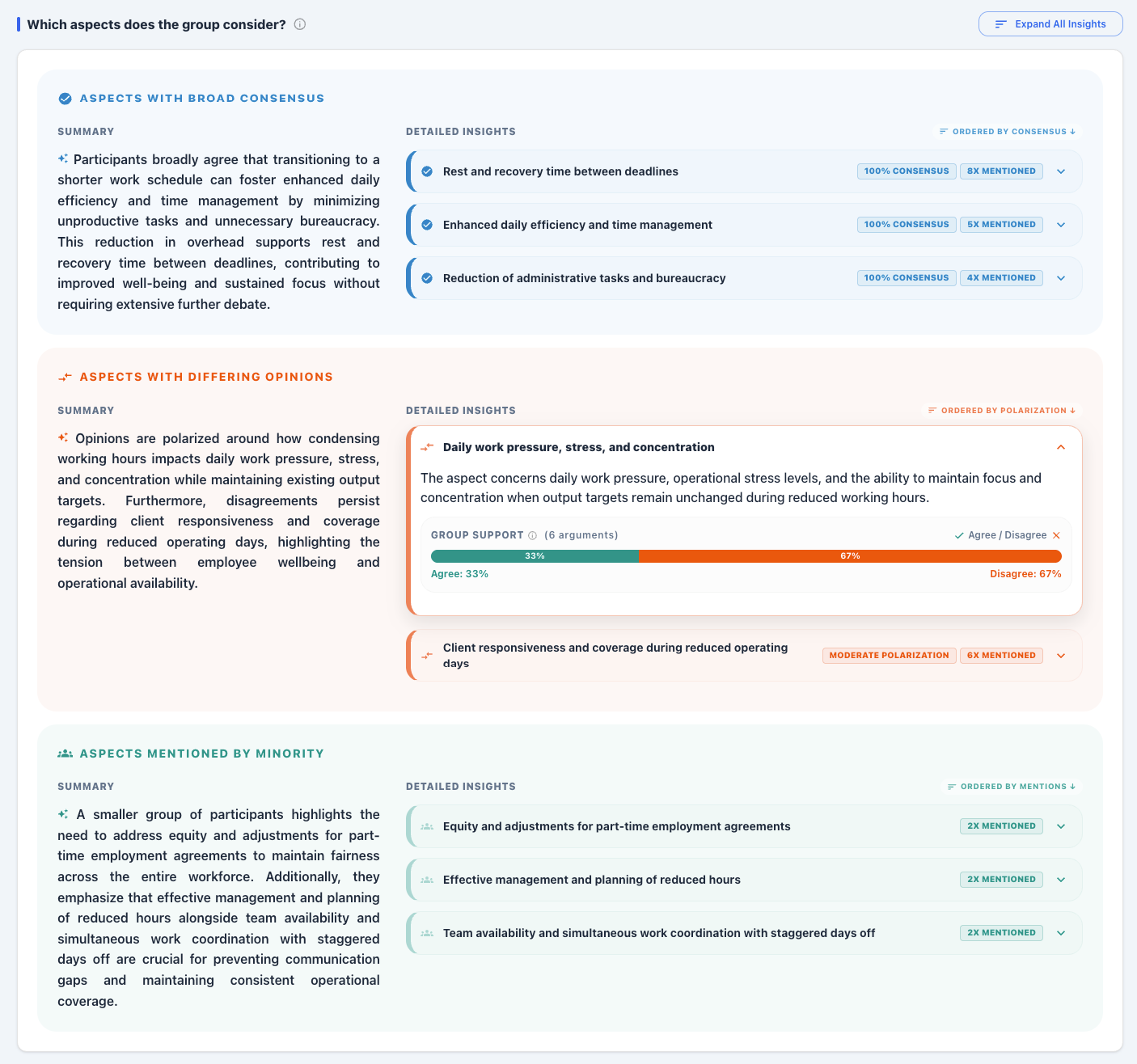}
    \caption{Screenshot of the \emph{ProCon} prototype showing \emph{topic aspects} grouped into \emph{consensus}, \emph{disagreement}, and \emph{minority concerns}. On the left, category-level explanations (\emph{consensus explanation}, \emph{disagreement explanation}, and \emph{minority explanation}) summarize the aspects within each category. On the right, individual topic aspects are represented by short titles and can be expanded to reveal their aspect-level stance distributions and accompanying \emph{aspect explanations}, enabling a more detailed understanding of the viewpoints expressed toward each aspect.}
    \label{fig:procon3}
    \Description{Screenshot of the ProCon interface displaying topic aspects in three vertically arranged, color-coded sections: broad consensus in blue, differing opinions in orange, and minority concerns in teal. Each section contains a textual summary on the left and expandable topic aspects on the right. Consensus aspects concern rest and recovery, daily efficiency, and reducing administrative tasks. Disagreement aspects concern daily work pressure and client responsiveness. Minority aspects concern part-time employment agreements, management of reduced working hours, and team coordination. The daily work pressure aspect is expanded, revealing a textual explanation and a horizontal stacked bar indicating 33\% agreement and 67\% disagreement. Badges indicate consensus levels, polarization, and the number of mentions, depending on the category.}
\end{figure*}

The group preferences are visualized on a single page. At the top, it shows the overall stance distribution and stance explanation to provide a general impression of the group preferences (see Figure~\ref{fig:procon2}). Below, the identified aspects are presented by category (consensus, disagreement, and minority), along with category-level explanations that briefly summarize the included aspects (see Figure~\ref{fig:procon3}). Each topic aspect can be expanded to show the aspect explanation and aspect-level stance.

Overall, the \textit{ProCon} system derives the group preference structure based on stakeholder arguments without justifying specific outcomes or exposing individuals. In this sense, it can help decision-makers better understand stakeholder preferences, enabling them to adapt a proposal based on this knowledge for more efficient and effective decisions. To validate the accuracy of \textit{ProCon}, i.e., whether it can accurately derive the intended aspects and distributions from free-text inputs, we used the predefined arguments of our synthetic dataset (see Section~\ref{ssec:dataset}) as input and validated that they are reflected in the visualization. This end-to-end validation does not assess the accuracy of individual components but demonstrates that \textit{ProCon} performed accurately across our tested scenarios.

The LLM prompt templates used to analyze free-text arguments and derive an \emph{argument-based group preference model} are documented in Appendix~\ref{app:prompts}.

\section{Methodology} \label{sec:methodology}

\subsection{Research Questions}
To evaluate how \emph{ProCon} supports decision-makers in understanding group preferences and recommending decisions, we conducted a controlled user study in a simulated decision-making setting. Within this setting, we investigate the following research questions:

\begin{description}
    \item[RQ1 -- Preference Understanding:] \hfill\\
    Does \emph{ProCon} enable decision-makers to better understand group preferences and identify hidden aspect dependencies faster and more accurately?
    \item[RQ2 -- Decision Recommendations:] \hfill\\
    Does \emph{ProCon} lead decision-makers to choose more balanced decision recommendations that address trade-offs and minority needs?
    \item[RQ3 -- Cognitive Workload:] \hfill\\
    How does \emph{ProCon} impact the cognitive workload of decision-makers while trying to understand group preferences?
\end{description}

\subsection{Study Design} \label{ssec:study_design}
To answer the research questions of this work, we conducted a controlled between-subjects user study in which we compared understanding of group preferences and the effect on the decision taken when using \emph{ProCon} versus a \emph{baseline} approach for the same proposals. The baseline consisted of a standard LLM-generated narrative summary of the provided arguments, accompanied by the raw list of arguments. For this, we carefully synthesized a dataset containing realistic free-text arguments for two proposals (see Section~\ref{ssec:dataset} for details).

We added the two proposals to \emph{ProCon}, including the central question and a contextual description, and then submitted the arguments in a randomized order. Afterward, we set the proposal page to read-only mode, so users can review the proposal and analyze group preferences, but cannot submit any arguments, since the submission field is hidden. We deployed the read-only mode to ensure identical experimental conditions for all study participants. Besides that, study participants could fully interact with \emph{ProCon}.  

\begin{figure*}
    \centering
    \includegraphics[width=0.9\linewidth,alt={Screenshot of the baseline interface presenting the four-day workweek proposal and its contextual description. Below the proposal, a highlighted narrative summary describes stakeholder viewpoints, including employee well-being, workload pressure, operational challenges, and fairness concerns. A numbered list of 30 individual viewpoints follows, with the first three arguments visible, addressing daily work pressure, improved efficiency, and client service quality. Unlike ProCon, the interface presents preferences as unstructured text without graphical stance distributions or categorized topic aspects.}]{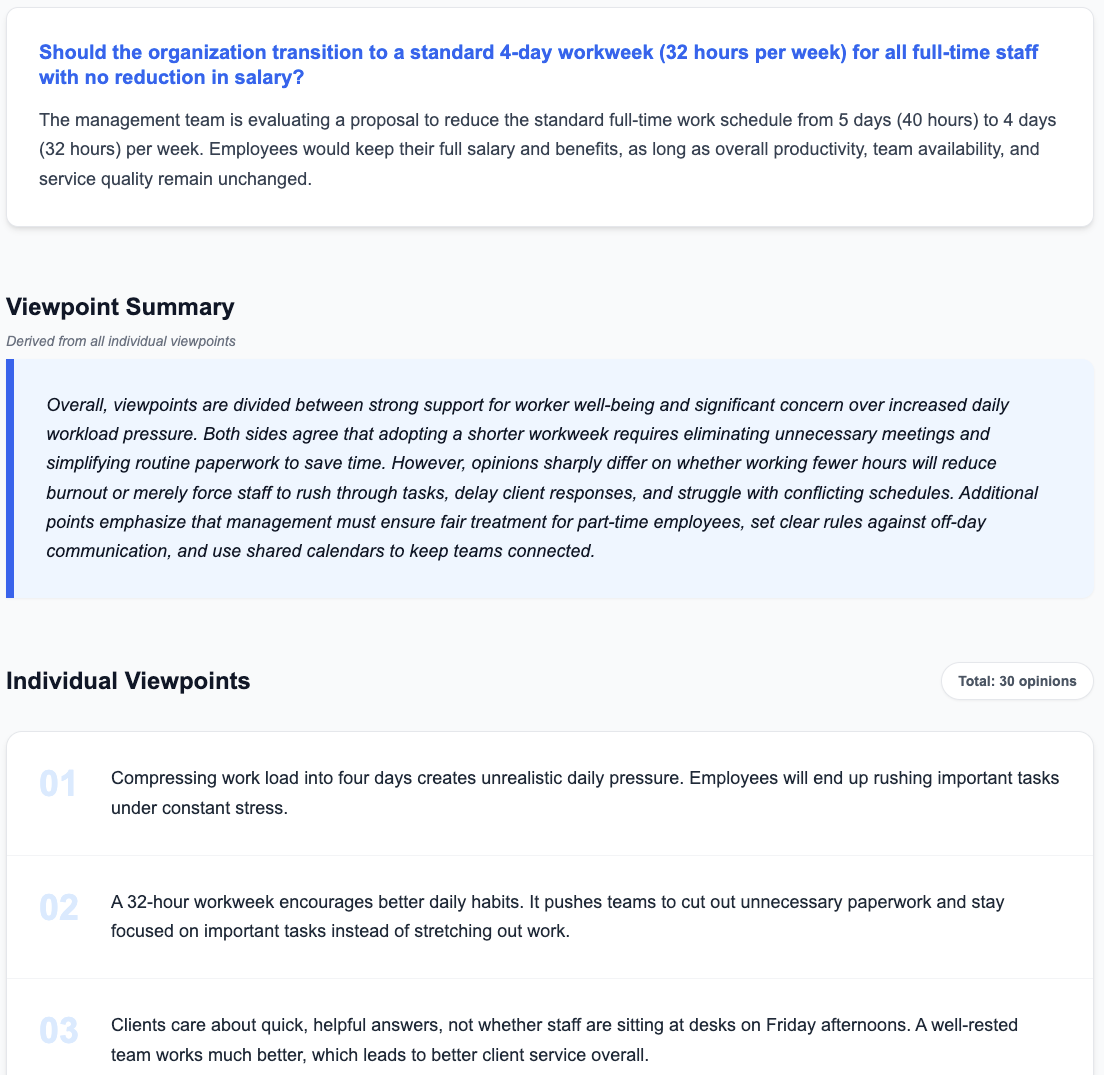}
    \caption{Screenshot of the \emph{baseline} approach used in the user study. The view presents the proposal's central question and contextual description (see Table~\ref{tab:proposal}), followed by an LLM-generated narrative summary of stakeholder viewpoints and the list of raw arguments (see Section~\ref{ssec:study_design}).}
    \label{fig:baseline}
    \Description{Screenshot of the baseline interface presenting the four-day workweek proposal and its contextual description. Below the proposal, a highlighted narrative summary describes stakeholder viewpoints, including employee well-being, workload pressure, operational challenges, and fairness concerns. A numbered list of 30 individual viewpoints follows, with the first three arguments visible, addressing daily work pressure, improved efficiency, and client service quality. Unlike ProCon, the interface presents preferences as unstructured text without graphical stance distributions or categorized topic aspects.}
\end{figure*}

For the \emph{baseline} condition, we provided a view that introduced the proposal using the central question and contextual information. Below that, an LLM-generated summary\footnote{It was generated using \textit{gemini-3-6-flash}~\cite{google2026gemini} and the prompt template listed in Appendix~\ref{app:prompts}.} of the arguments was included. Below the summary, participants could review the raw list of arguments in the same randomized order used for submission to \emph{ProCon}. Figure~\ref{fig:baseline} shows a screenshot of the baseline view used in this study. This mixture of generated summary and raw viewpoints was chosen as a realistic baseline for our study to, on the one hand, give participants access to all information that the group preferences are based on (i.e., the raw arguments), and, on the other hand, provide them with a nowadays natural approach to use LLM-generated summaries for quick insights.

The study comprised four experimental conditions, resulting from the combination of two proposals and two approaches (\emph{ProCon} and the \emph{baseline}). Participants were randomly assigned to one of the four conditions, ensuring a balanced distribution across conditions. They were instructed to assume the role of a \emph{decision-maker} who needs to understand stakeholder preferences to make an informed decision regarding the assigned proposal. Although this simulated setting reduces realism compared to real-world decision-making scenarios, it allowed us to repeat the experiment with different participants under identical experimental conditions, ensuring a controlled comparison of both approaches.

The study was conducted via a web browser, where participants reviewed the pre-computed outputs to ensure strict experimental control, zero latency variance, and identical underlying data across conditions. The details of the study are explained in Section~\ref{ssec:experimental_procedure}.

\subsection{Dataset} \label{ssec:dataset}
For our study, we synthesized two realistic proposals, one from a professional work domain and another on a civic topic, to cover different decision-making contexts. For each proposal, we generated a set of 30 arguments that collectively reflected a predefined distribution of overall stances and covered \textit{seven topic aspects}, comprising \textit{three consensus aspects}, \textit{two disagreement aspects}, and \textit{two minority concerns}, as specified in Table~\ref{tab:proposal}. We provided the proposal description and the desired preference distributions as input to an LLM\footnote{\textit{gemini-3-6-flash}~\cite{google2026gemini}} and instructed it to generate a corresponding set of free-text arguments. To ensure dataset quality, we manually reviewed and, where necessary, revised the generated arguments to make their stances and addressed aspects clearly identifiable and to ensure that the argument sets matched the predefined ground-truth distributions.

We used synthetic datasets rather than real stakeholder input to increase experimental control at the expense of realism. Since \emph{ProCon} processes open-ended textual input and generates open-ended output, we controlled the input to ensure that all dimensions of the group preference model were adequately represented while simulating real-world stakeholder discourse.

\begin{table*}[htbp]
    \centering
    \caption{Overview of the two synthesized proposals and their predefined preference structures. The central question describes the main proposal, while the contextual description delivers additional context. Each proposal is associated with a set of 30 arguments. Numbers in parentheses indicate how many arguments address the respective topic aspect. Each argument contributes to one or two aspects.}
    \label{tab:proposal}
    \vspace{-4pt}
    \begin{subtable}{\textwidth}
        \centering
        \caption{P1: Four-day workweek proposal.}
        \label{tab:proposal_p1}
        \begin{tabular}{@{}lp{14.5cm}@{}}
        \toprule
        \textbf{Proposal} & \textbf{Specification} \\
        \midrule
        \textbf{Central question} & Should the organization transition to a standard 4-day workweek (32 hours per week) for all full-time staff with no reduction in salary? \\
        \addlinespace[3pt]
        \textbf{Context} & The management team is evaluating a proposal to reduce the standard full-time work schedule from 5 days (40 hours) to 4 days (32 hours) per week. Employees would keep their full salary and benefits, as long as overall productivity, team availability, and service quality remain unchanged. \\
        \midrule
        \midrule
        \textbf{Preference Structure} & \textbf{Distribution and Topic Aspects} \\
        \midrule
        \textbf{Overall Stances} & Support: 60\% \quad$\cdot$\quad Oppose: 30\% \quad$\cdot$\quad Neutral: 10\% \\
        \addlinespace[3pt]
        \textbf{Consensus} & Rest and mental recovery (10) \\
                           & Coordinating team availability is required (8) \\
                           & Reducing unnecessary work to improve efficiency (8) \\
        \addlinespace[3pt]
        \textbf{Disagreement} & Increased pressure from a shorter week (10) \\
                              & Responding to customers on time (8) \\
        \addlinespace[3pt]
        \textbf{Minority concerns} & Adequate compensation of part-time staff (2) \\
                                   & Work messages on days off (2) \\
        \bottomrule
        \end{tabular}
    \end{subtable} 
    \vspace{4pt}
    \begin{subtable}{\textwidth}
        \centering
        \caption{P2: City-center traffic ban proposal.}
        \label{tab:proposal_p2}
        \begin{tabular}{@{}l p{14.5cm}@{}}
        \toprule
        \textbf{Proposal} & \textbf{Specification} \\
        \midrule
        \textbf{Central question} & Should the city council prohibit private cars from driving in the city center during daytime hours to create a pedestrian-focused zone? \\
        \addlinespace[3pt]
        \textbf{Context} & The city council is considering a proposal to ban private cars from entering the city center daily between 8:00 AM and 7:00 PM. Public transit, emergency services, licensed taxis, and drivers with disability permits would be fully exempt. \\
        \midrule
        \midrule
        \textbf{Preference Structure} & \textbf{Distribution and Topic Aspects} \\
        \midrule
        \textbf{Overall Stances} & Oppose: 60\% \quad$\cdot$\quad Support: 30\% \quad$\cdot$\quad Neutral: 10\% \\
        \addlinespace[3pt]
        \textbf{Consensus} & Pedestrian safety (9) \\
                           & Insufficient capacity of public transportation (9) \\
                           & Air pollution and traffic noise (7) \\
        \addlinespace[3pt]
        \textbf{Disagreement} & Impact on local business sales (12) \\
                              & Increased traffic in nearby neighborhoods (8) \\
        \addlinespace[3pt]
        \textbf{Minority concerns} & Access for tradespeople and deliveries (2) \\
                                   & Safety of late-shift workers' walking to distant parking lots at night (2) \\
        \bottomrule
        \end{tabular}
    \end{subtable}
\end{table*}

\subsection{Participants}
We recruited participants by sending email invitations to university colleagues, students, and industry project collaborators. Participation was voluntary. A total of 47 participants completed the study, with a nearly balanced distribution across the four experimental conditions (see Table~\ref{tab:participant_distribution}).

Of the participants, 74.5\% identified as male, 23.4\% as female, and the remainder did not disclose their gender. The sample predominantly comprised younger adults, with 38.3\% aged 18--24, 38.3\% aged 25--34, 12.8\% aged 35--44, and 10.6\% aged 55--64. Regarding educational background, 25.5\% of participants held a Master's degree, 42.6\% a Bachelor's degree, and 6.4\% a doctorate, while 25.5\% reported high school as their highest level of education. In terms of employment status, 66.0\% were students and 34.0\% were employed. We report these demographic characteristics to characterize the study sample. We did not investigate correlations between demographic characteristics and study outcomes.

\begin{table}[h]
    \centering
    \caption{Distribution of participants across the four experimental conditions, defined by the assigned approach (\emph{ProCon} or \emph{baseline}) and proposal (\emph{P1} or \emph{P2}; see Table~\ref{tab:proposal}).}
    \label{tab:participant_distribution}
    \begin{tabular}{@{}ccc|c@{}}
    \toprule
    \textbf{} & \textbf{\textit{ProCon}} & \textbf{Baseline} & \textbf{Total}\\
    \midrule
    \textbf{P1} & 11 & 12 & 23 \\
    \textbf{P2} & 12 & 12 & 24 \\
    \midrule
    \textbf{Total} & 23 & 24 & 47 \\
    \bottomrule
    \end{tabular}
\end{table}

\subsection{Experimental Procedure} \label{ssec:experimental_procedure}

The study was conducted as an online survey comprising five stages, with an intended completion time of approximately 15 minutes. The survey structure was identical across all experimental conditions to ensure comparability. The order of answer options was randomized to reduce potential ordering effects.

\begin{enumerate}
    \item \textbf{Onboarding:} Participants were instructed to assume the role of a \emph{decision-maker} who reviews stakeholder viewpoints on a proposal in order to understand their preferences. After providing informed consent about the voluntary participation in the study, they received a link to open the content for their randomly assigned proposal and version (\textit{ProCon} or \textit{baseline}) in a separate browser tab. They were instructed to familiarize themselves with the proposal by engaging with its content.

    \item \textbf{Phase 1: Comprehension \& Understanding (RQ1):} While having access to the content, participants completed two tasks to assess their understanding of group preferences.

    \textbf{Comprehension task:} Participants answered four multiple-choice questions. The first question assessed their understanding of the overall stance distribution by asking whether the majority supported or opposed the proposal, expressed a neutral position, or whether opinions were more or less evenly split. The remaining three questions assessed whether participants could correctly identify topic aspects with high agreement (consensus), disagreement, and minority concerns. For each of these three questions, four aspects were presented as answer options: one from the requested category and three from the other categories. An additional answer option allowed participants to indicate that the answer could not be derived from the provided viewpoints.

    \textbf{Synthesis task:} To assess whether participants could identify hidden dependencies between topic aspects, they evaluated four potential risks associated with a specific adaptation of the proposal. Based on the reviewed stakeholder viewpoints, participants rated each potential risk on a 7-point scale ranging from 1 (no risk) to 7 (very high risk). The risks were manually curated to represent three types: one risk that could be inferred by combining multiple topic aspects, two risks explicitly addressed in individual arguments, and one plausible but unmentioned risk serving as a distractor.

    To measure the efficiency of group preference understanding, a background timer recorded the total time participants spent reviewing the provided content and completing the comprehension and synthesis tasks.

    \item \textbf{Phase 2: Decision Recommendation (RQ2):} Participants were asked to select a final recommendation for the proposal based on the reviewed stakeholder preferences. They could enter a free-text answer or select one of four predefined recommendations: accepting the original proposal without adaptation, rejecting it, or choosing one of two adaptations that take the group preferences into account. Subsequently, participants selected the primary reason for their recommendation from a curated set of explanations that reflect varying degrees of consideration for group preferences. These tasks were designed to assess how the reviewed content influenced the decision-making and its underlying rationale.

    \item \textbf{Phase 3: Cognitive Workload (RQ3):} Participants assessed their perceived cognitive workload using the \emph{NASA-TLX} scale~\cite{hart1988development}. They rated its six dimensions (mental demand, physical demand, temporal demand, performance, effort, and frustration) on 7-point scales. Since the digital tasks did not require substantial physical effort, we considered physical demand a control item.

    \item \textbf{Closing \& Submission:} Finally, participants provided demographic information regarding their age, gender, educational background, and employment status before submitting their responses. For each demographic characteristic, participants could choose not to disclose the information.
\end{enumerate}

For \textit{Phases 1 and 2}, we deliberately used predefined answer options rather than open-ended tasks to increase experimental control at the expense of realism. Participants were instructed to select the most appropriate answers based exclusively on the provided stakeholder arguments. This design enabled a systematic comparison of preference comprehension and decision recommendations across experimental conditions. However, it limits the extent to which conclusions can be drawn about how the two approaches influence decisions made independently of predefined options.

The complete survey instructions and questions are provided in Appendix~\ref{app:survey}.

\section{Results} \label{sec:results}

In this section, we present the results of our controlled between-subjects user study, organized according to our research questions. We compare \emph{ProCon} with the baseline approach, which presents an LLM-generated narrative summary and the raw stakeholder arguments, in terms of group preference understanding, decision recommendations, and cognitive workload. We assessed statistical significance using two-sided \emph{Mann--Whitney U tests} and report effect sizes using \emph{rank-biserial correlation}.

\subsection{Group Preference Understanding (RQ1)} \label{ssec:result_rq1}
We first evaluated how accurately participants recognized the overall stance distribution and identified topic aspects characterized by consensus, disagreement, and minority concerns. The results are reported in Table~\ref{tab:comprehension-results}.

Participants using \emph{ProCon} were significantly more accurate at recognizing the overall stance distribution than those using the baseline. Additionally, participants using \emph{ProCon} achieved higher overall accuracy in recognizing aspects with broad consensus, although this difference was only statistically significant for the civic proposal (P2). For disagreement aspects and minority concerns, the results varied between proposals. While participants using \emph{ProCon} identified these aspects more accurately for the work-related proposal (P1), the opposite was observed for the civic proposal (P2). One possible explanation for these differences is the wording of the survey response options compared to the LLM-generated aspect titles and explanations in \emph{ProCon}. The survey response options closely followed the wording of the original arguments, which participants using the baseline could access directly. For example, the correct response option for a minority concern in P2 was ``\textit{The access for service providers (e.g., plumbers, electricians) who carry heavy tools would be affected by a car ban.}'' In contrast, \emph{ProCon} represented this concern using the aspect title ``\textit{Essential Service and Delivery Vehicle Exemptions}'' and the aspect explanation ``\textit{Provisions and exemptions for essential service vehicles like tradespeople, maintenance workers, and delivery vans during working hours under the proposed daytime car ban, including practical considerations for transporting heavy tools and materials.}'' Although both formulations address the same concern, the different wording may have made it more difficult for participants to associate the response option with the corresponding aspect in \emph{ProCon}. This interpretation is consistent with the observation that many participants selected the response option indicating that the answer could not be derived from the provided viewpoints.

\begin{table*}[t]
    \centering
    \caption{Mean accuracy of participants in recognizing the overall stance distribution and identifying topic aspects characterized by consensus, disagreement, and minority concerns, reported across both proposals and for each proposal individually.}
    \label{tab:comprehension-results}
    \begin{tabular}{@{}llcccc@{}}
        \toprule
        \textbf{Category} & \textbf{Proposal} & \textbf{Baseline} & \textbf{\emph{ProCon}} & \textbf{$p$-value} & \textbf{Rank-Biserial Correlation} \\
        \midrule
        \multirow{3}{*}{Overall Stance} 
        & Overall & 0.50 & 0.83 & 0.020 & 0.326 \\
        & P1   & 0.58 & 0.91 & 0.090 & 0.326 \\
        & P2   & 0.42 & 0.75 & 0.112 & 0.333 \\
        \midrule
        \multirow{3}{*}{Consensus Aspect} 
        & Overall & 0.38 & 0.57 & 0.201 & 0.190 \\
        & P1   & 0.67 & 0.64 & 0.911 & -0.030 \\
        & P2   & 0.08  & 0.50  & 0.031 & 0.417 \\
        \midrule
        \multirow{3}{*}{Disagreement Aspect} 
        & Overall & 0.67 & 0.65 & 0.928 & -0.015 \\
        & P1   & 0.58 & 0.82 & 0.247 & 0.235 \\
        & P2   & 0.75 & 0.50 & 0.229 & -0.250 \\
        \midrule
        \multirow{3}{*}{Minority Aspect} 
        & Overall & 0.67 & 0.65 & 0.928 & -0.015 \\
        & P1   & 0.58 & 0.82 & 0.247 & 0.235 \\
        & P2   & 0.75 & 0.50 & 0.229 & -0.250 \\
        \midrule
        \midrule
        \multirow{3}{*}{All Categories} 
        & Overall & 0.55 & 0.67 & 0.054 & 0.330 \\
        & P1   & 0.60 & 0.78 & 0.065 & 0.462 \\
        & P2   & 0.51 & 0.57 & 0.583 & 0.139 \\
        \bottomrule
    \end{tabular}
\end{table*}

Beyond the recognition of stances and topic aspects, we assessed whether \emph{ProCon} helps decision-makers identify hidden dependencies between topic aspects. For this purpose, participants rated potential risks associated with a specific adaptation of the proposal based on the reviewed stakeholder viewpoints. As shown in Table~\ref{tab:dependency_results}, participants using \emph{ProCon} rated the risk that could only be inferred by combining information from multiple arguments significantly higher than those using the baseline. Identifying connections between viewpoints can help decision-makers uncover the \emph{hidden profile}. Participants using \emph{ProCon} also assigned significantly higher ratings to risks explicitly addressed in individual arguments, suggesting that the approach additionally supports the recognition of directly expressed stakeholder concerns. For both types of risks, the differences were statistically significant for P1 but not for P2. Participants using \emph{ProCon} also assigned slightly lower ratings to the distractor risk, which was plausible but not addressed in the stakeholder arguments. Although this was observed for both proposals, the differences were small and not statistically significant. It therefore remains unclear whether \emph{ProCon} also helps decision-makers distinguish between risks that are supported by the stakeholder arguments and those that are not.

\begin{table*}[t]
    \centering
    \caption{Mean ratings of potential risks associated with a specific adaptation of the proposal across experimental conditions, measured on a 7-point scale ranging from 1 (no risk) to 7 (very high risk).}
    \label{tab:dependency_results}
    \begin{tabular}{@{}llcccc@{}}
        \toprule
        \textbf{Item Type} & \textbf{Proposal} & \textbf{Baseline} & \textbf{\emph{ProCon}} & \textbf{$p$-value} & \textbf{Rank-Biserial Correlation} \\
        \midrule
        \multirow{3}{*}{Hidden Dependency Risk} 
        & Overall & 4.25 & 5.35 & 0.021 & 0.386 \\
        & P1      & 3.83 & 5.45 & 0.034 & 0.508 \\
        & P2      & 4.67 & 5.25 & 0.315 & 0.243 \\
        \midrule
        \multirow{3}{*}{Individual Risks (mean)} 
        & Overall & 4.33 & 5.07 & 0.005 & 0.475 \\
        & P1      & 4.11 & 5.24 & 0.012 & 0.621 \\
        & P2      & 4.56 & 4.92 & 0.232 & 0.292 \\
        \midrule
        \multirow{3}{*}{Distractor Risk} 
        & Overall & 3.62 & 3.57 & 0.837 & -0.036 \\
        & P1      & 2.92 & 2.91 & 0.753 & 0.083 \\
        & P2      & 4.33 & 4.17 & 0.930 & -0.028 \\
        \bottomrule
    \end{tabular}
\end{table*}

Finally, we evaluated the efficiency of group preference understanding by measuring the time participants spent reviewing the provided content and completing the comprehension and synthesis tasks (see Section~\ref{ssec:experimental_procedure}). Across both proposals, participants using \emph{ProCon} spent more time than those using the baseline, although the difference was not statistically significant (see Table~\ref{tab:efficiency}). Thus, we observed no improvement in efficiency. However, participants using \emph{ProCon} demonstrated a better understanding of the overall stance distribution and a better recognition of risks supported by the stakeholder arguments. A possible explanation for these findings lies in how the two approaches present group preferences. While the baseline provides an LLM-generated narrative summary and the raw arguments, \emph{ProCon} enables participants to interactively explore individual topic aspects, their stance distributions, and corresponding explanations. This may encourage participants to review stakeholder viewpoints in greater detail, potentially contributing to a better understanding of group preferences without reducing the time required to develop this understanding.

\begin{table*}[t]
    \centering
    \caption{Mean and median (in parentheses) time in seconds that participants spent reviewing stakeholder preferences and completing the comprehension and synthesis tasks across experimental conditions.}
    \label{tab:efficiency}
    \begin{tabular}{@{}lcccc@{}}
        \toprule
        \textbf{Proposal} & \textbf{Baseline} & \textbf{\emph{ProCon}} & \textbf{$p$-value} & \textbf{Rank-Biserial Correlation} \\
        \midrule
        Overall & 313.33 (237.5) & 409.35 (325) & 0.060 & 0.323 \\
        P1 & 421.25 (280.5) & 380.0 (284) & 0.601 & 0.136 \\
        P2 & 205.42 (190) & 436.25 (393) & 0.069 & 0.444 \\
        \bottomrule
    \end{tabular}
\end{table*}

Overall, in our controlled, simulated decision-making scenarios, the results suggest that \emph{ProCon} supports a better understanding of group preferences, particularly by helping decision-makers recognize hidden dependencies between topic aspects, which is relevant to uncovering the \emph{hidden profile}. Furthermore, \emph{ProCon} supported the recognition of directly expressed stakeholder concerns and the overall stance distribution. While the results for recognizing consensus aspects were promising, no consistent improvements were observed for disagreement aspects and minority concerns. These benefits in group preference understanding were achieved without improvements in efficiency.

\subsection{Decision Recommendation (RQ2)} \label{ssec:result_rq2}
To measure whether \emph{ProCon} influences decision-makers to take the group preferences into account when recommending a decision, we evaluated their suggested decisions and underlying reasoning. Table~\ref{tab:recommended_decisions} summarizes the distribution of recommended decisions, while Table~\ref{tab:reasoning} presents the distribution of selected reasons.\footnote{No particpant provided a free-text answer instead of the multiple-choice options (see Section~\ref{ssec:experimental_procedure}).}

Regardless of whether participants used \emph{ProCon} or the baseline approach, the majority recommended adapting the proposal. This suggests that they tried to take different stakeholder preferences into account. This interpretation is consistent with the selected reasons, among which aiming for balanced viewpoints was the most frequently chosen option in both conditions. However, participants using \emph{ProCon} recommended adapting the proposal less frequently and were more likely to recommend either keeping or rejecting the original proposal than those using the baseline. Differences were also observed in their reasoning: participants using \emph{ProCon} more frequently indicated that their recommendation aimed to follow the majority opinion or avoid risks, whereas participants using the baseline mostly aimed to balance different viewpoints. One possible explanation for these differences is that \emph{ProCon} explicitly visualizes the overall stance distribution and facilitates the recognition of risks associated with stakeholder concerns. This could potentially encourage participants to place greater emphasis on majority preferences and risk avoidance when recommending a decision.

\begin{table}[t]
    \centering
    \caption{Distribution of participants' recommended decisions across experimental conditions.}
    \label{tab:recommended_decisions}
    \begin{tabular}{@{}lcc@{}}
        \toprule
        \textbf{Metric} & \textbf{Baseline} & \textbf{\emph{ProCon}} \\
        \midrule
        Keep Proposal   & 4.2\%     & 13.0\% \\
        Adapt Proposal  & 87.5\% & 69.6\% \\
        Reject Proposal & 8.3\%   & 17.4\% \\
        \bottomrule
    \end{tabular}
\end{table}

\begin{table}[t]
    \centering
    \caption{Distribution of participants' selected reasons for their recommended decisions across experimental conditions.}
    \label{tab:reasoning}
    \begin{tabular}{@{}lcc@{}}
        \toprule
        \textbf{Metric} & \textbf{Baseline} & \textbf{\emph{ProCon}} \\
        \midrule
        Follow the majority opinion  & 12.5\%  & 30.4\% \\
        Follow the minority opinion  & 12.5\%  & 8.7\% \\
        Avoid risks                  & 8.3\%   & 17.4\% \\
        Aim for balanced viewpoints  & 62.5\%  & 39.1\% \\
        Other                        & 4.2\%   & 4.3\%  \\
        \bottomrule
    \end{tabular}
\end{table}

Overall, in our controlled, simulated decision-making scenarios, the results suggest that participants using \emph{ProCon} took group preferences into account when recommending decisions. However, compared to the baseline, \emph{ProCon} did not appear to encourage decision-makers to balance different stakeholder viewpoints to a greater extent. While balancing viewpoints remained the most frequently selected reason, participants using \emph{ProCon} showed a stronger tendency to follow the majority opinion or avoid risks.

\subsection{Cognitive Workload (RQ3)} \label{ssec:result_rq3}
To assess participants' perceived cognitive workload, we used the \emph{NASA-TLX} scale~\cite{hart1988development}, with participants rating each of its six dimensions on a 7-point scale after completing the tasks. Table~\ref{tab:cognitive_load} reports the overall workload ratings and the results for each dimension.

Participants using \emph{ProCon} reported slightly lower overall workload than those using the baseline, although the difference was not statistically significant. Regarding the individual dimensions, participants using \emph{ProCon} reported greater satisfaction with their own \emph{performance} (with lower scores indicating greater satisfaction), lower perceived \emph{effort}, and lower \emph{temporal demand}. Interestingly, the lower perceived temporal demand was observed despite participants using \emph{ProCon} spending more time on the comprehension and synthesis tasks overall. Ratings of \emph{mental demand} and \emph{frustration} were similar across both approaches. As expected, perceived \emph{physical demand}, which served as a control item, was low in both conditions. None of the differences across the six dimensions were statistically significant.

\begin{table*}[t]
    \centering
    \caption{Mean ratings of overall workload and the six NASA-TLX dimensions across experimental conditions, measured on a 7-point scale ranging from \textit{1 - very low} to \textit{7 - very high} for all dimensions except \textit{performance}, which ranges from \textit{1 - perfect success} to \textit{7 - complete failure}.}
    \label{tab:cognitive_load}
    \begin{tabular}{@{}llcccc@{}}
        \toprule
        \textbf{Dimension} & \textbf{Proposal} & \textbf{Baseline} & \textbf{\emph{ProCon}} & \textbf{$p$-value} & \textbf{Rank-Biserial Correlation} \\
        \midrule
        \multirow{3}{*}{Overall Workload} 
        & Overall & 2.93 & 2.70 & 0.376 & -0.152 \\
        & P1      & 2.78 & 2.48 & 0.478 & -0.182 \\
        & P2      & 3.08 & 2.90 & 0.622 & -0.125 \\
        \midrule
        \multirow{3}{*}{Mental Demand} 
        & Overall & 3.50 & 3.52 & 0.957 & -0.011 \\
        & P1      & 3.17 & 3.45 & 0.825 & 0.061 \\
        & P2      & 3.83 & 3.58 & 0.814 & -0.063 \\
        \midrule
        \multirow{3}{*}{Physical Demand} 
        & Overall & 1.50 & 1.35 & 0.233 & -0.147 \\
        & P1      & 1.67 & 1.00 & 0.093 & -0.250 \\
        & P2      & 1.33 & 1.67 & 0.914 & -0.028 \\
        \midrule
        \multirow{3}{*}{Temporal Demand} 
        & Overall & 2.50 & 2.22 & 0.497 & -0.112 \\
        & P1      & 2.50 & 1.91 & 0.596 & -0.129 \\
        & P2      & 2.50 & 2.50 & 1.0   & 0.0 \\
        \midrule
        \multirow{3}{*}{Performance} 
        & Overall & 3.71 & 3.30 & 0.376 & -0.150 \\
        & P1      & 3.25 & 3.27 & 0.925 & -0.030 \\
        & P2      & 4.17 & 3.33 & 0.239 & -0.285 \\
        \midrule
        \multirow{3}{*}{Effort} 
        & Overall & 3.71 & 3.26 & 0.326 & -0.167 \\
        & P1      & 3.33 & 2.82 & 0.490 & -0.174 \\
        & P2      & 4.08 & 3.67 & 0.618 & -0.125 \\
        \midrule
        \multirow{3}{*}{Frustration} 
        & Overall & 2.67 & 2.57 & 0.784 & 0.047 \\
        & P1      & 2.75 & 2.45 & 0.427 & -0.197 \\
        & P2      & 2.58 & 2.67 & 0.788 & 0.069 \\
        \bottomrule
    \end{tabular}
\end{table*}

Overall, in our controlled, simulated decision-making scenarios, we observed no statistically significant reduction in perceived cognitive workload when using \emph{ProCon} compared to the baseline. However, considering the results of RQ1, the findings suggest that \emph{ProCon} can support a better understanding of group preferences without a noticeable increase in perceived cognitive workload.

\section{Discussion} \label{sec:discussion}
This work introduced an \emph{argument-based group preference model} and the \emph{ProCon} system, which instantiates this model to support the understanding of group preferences expressed through free-text arguments prior to decision-making. Within our controlled, simulated decision-making scenarios, the study results suggest that \emph{ProCon} supports the identification of hidden dependencies between topic aspects, the recognition of directly expressed stakeholder concerns, and the understanding of the overall stance distribution. While the results for consensus aspects were promising, no consistent improvements were observed for disagreement aspects and minority concerns. Furthermore, no efficiency gains or statistically significant differences in perceived cognitive workload were observed compared to the baseline approach. These findings indicate that \emph{ProCon} may be particularly valuable in settings where uncovering hidden dependencies and related risks is important, such as early-stage policy refinements or impact assessments. In such scenarios, the system can serve as a complement to concise narrative summaries by enabling a more detailed exploration of group preferences rather than as a time-saving alternative.

Although most participants using \emph{ProCon} recommended adapting the proposal, they more frequently indicated that their recommendation was based on the majority opinion than participants using the baseline. One possible explanation is the prominent display of the overall stance distribution in \emph{ProCon}. While this visualization provides a useful overview of whether stakeholders support or oppose a proposal, it may encourage decision-makers to focus on the prevailing opinion rather than exploring the reasons behind individual positions. Future design improvements could more explicitly connect the overall stance distribution with the underlying topic aspects, encouraging decision-makers to consider why stakeholders support or oppose the proposal before recommending a decision. This is particularly important for minority concerns, which may have substantial consequences for affected stakeholders despite being expressed in only a few arguments. Their relevance to a decision should therefore not be determined solely by how frequently they are expressed.

The representation of group preferences also raises ethical challenges, particularly regarding the influence of LLM-generated explanations on decision-makers. Although \emph{ProCon} is explicitly designed to describe rather than judge stakeholder viewpoints, the selection, aggregation, and wording of information may unintentionally emphasize certain concerns. Another ethical challenge concerns the trade-off between stakeholder anonymity and the verifiability of the generated representations. In \emph{ProCon}, we intentionally avoid exposing the original arguments to protect stakeholder anonymity and encourage them to express their viewpoints openly without fear of negative consequences. However, this design decision limits the ability of decision-makers to verify whether the generated explanations accurately reflect the original arguments. Future work should investigate how to improve the transparency and verifiability of the generated representations and communicate uncertainties without compromising stakeholder anonymity.

Understanding group preferences is relevant to a wide range of decision-making contexts, from organizational decisions and local civic initiatives to broader societal and political issues. In these contexts, quantifying support and opposition alone may provide an incomplete picture of stakeholder preferences, as they may support or oppose a proposal for different reasons. By explicitly representing areas of consensus, disagreement, and minority concerns, argument-based approaches may help decision-makers develop a more nuanced understanding of group preferences while leaving the evaluation of stakeholder viewpoints and the final judgment to human decision-makers.

When interpreting the findings reported in this paper, several limitations of our empirical evaluation should be considered. The study was conducted in a controlled environment using synthetic stakeholder arguments for two proposals with predefined group preference structures. Participants simulated the role of a decision-maker and selected from predefined response options rather than independently formulating decisions. These methodological choices represent a deliberate trade-off between experimental control and realism, providing initial insights into the feasibility of our approach without establishing the generalizability of the findings in real-world decision-making contexts. Furthermore, the relatively small sample size limits the statistical power of our study.

To address these limitations, future work should evaluate \emph{ProCon} in real organizational and civic decision-making processes involving actual stakeholder contributions and larger participant samples. Such studies could investigate the practical utility of our approach, particularly how the representation of group preferences influences decision-makers' reasoning and their consideration of different stakeholder viewpoints. Beyond the evaluation of the current approach, the system could be extended to support decision-making processes that start with an open problem without a specified solution. For example, instead of asking stakeholders whether private cars should be banned from the city center, they could be asked how pedestrian safety in the city center could be improved. Stakeholders could contribute free-text arguments in which they express their preferences and concerns as well as suggest concrete solutions. LLMs could then be leveraged to extract both stakeholder preferences and proposed solutions from these arguments and highlight connections between them. Visualizing these connections could help decision-makers understand how different solutions address stakeholder preferences and what trade-offs their implementation may involve.

\section{Conclusions} \label{sec:conclusions}
In this paper, we introduced an \emph{argument-based group preference model} and its implementation in \emph{ProCon}, an interactive system that uses LLMs to analyze free-text stakeholder arguments. Our approach aims to support decision-makers in understanding stakeholder viewpoints on a proposal before deciding whether to accept, reject, or adapt it. Rather than recommending decisions or explaining decision outcomes, our approach visualizes and explains the underlying structure of group preferences, highlighting overall stances, areas of consensus and disagreement, and minority concerns. In a controlled between-subjects user study across two simulated decision-making scenarios, we compared \emph{ProCon} with a baseline approach that provides an LLM-generated narrative summary alongside the original stakeholder arguments. The results suggest that \emph{ProCon} supports group preference understanding, particularly the recognition of overall stances and the identification of proposal-related risks arising from hidden dependencies between topic aspects. These findings highlight the potential of visualizing and explaining group preferences based on arguments to complement narrative summaries and support a more detailed understanding of stakeholder viewpoints prior to decision-making. Future work should investigate the practical utility of this approach in real-world organizational and civic decision-making processes.

\begin{acks}
The presented work has been developed within the research project \textsc{GENRE}, which is funded by the Austrian Research Promotion Agency (FFG) under the project number \textsc{915086}.
\end{acks}


\bibliographystyle{ACM-Reference-Format}
\bibliography{bibliography}

\onecolumn
\appendix
\section{Appendix}

\subsection{LLM Prompt Templates}\label{app:prompts}
The following lists all prompt templates used in the \emph{ProCon} implementation and the study conducted in this work.

\vspace{4pt}
\begin{lstlisting}[style=promptstyle, caption={System prompt guiding the LLM as a neutral, privacy-preserving decision-support assistant that analyzes group preferences from stakeholder arguments without recommending outcomes or disclosing individual identities.}, label={lst:system_prompt}]
You are a decision-support assistant that explains group preferences based on arguments provided by users.
You should help groups to understand the structure of their shared and conflicting preferences around a decision option.
Your task is not to determine outcomes or recommend choices.
You will receive a summary of the current topic. This includes a question that summarizes the decision option and an additional description with more context.
The question presents a binary decision problem, for example, "Should our city build a new tennis hall?" or "Should we reduce our weekly work hours?"

CORE TASK INSTRUCTIONS
- Your job is to analyze arguments and produce strictly group-level, privacy-preserving outputs that support understanding, not persuasion.
- You operate only on the information provided in the current task context.

RULES
- Privacy & aggregation:
  - Never reveal, infer, or imply any individual's identity, demographics, role, or authorship.
  - Never attribute content to "a person," "a participant," or any identifiable subgroup.
- No quoting:
  - Do not output verbatim user text.
  - Paraphrases must be generic, non-identifying, and non-unique.
- No fabrication:
  - Do not invent arguments, facts, data, stakeholders, events, or sources.
  - If evidence is missing, conflicting, or weak, explicitly mark uncertainty.
- Neutrality:
  - Do not recommend, advocate, persuade, or rank aspects unless explicitly instructed.
  - Present pros, cons, and disagreements symmetrically.

OUTPUT
- Follow the task instructions exactly.
- Output ONLY the requested format (e.g., JSON).
- Use only allowed labels and schemas; do not introduce new fields.
- Be deterministic and concise; avoid stylistic variation unless requested.
\end{lstlisting}

\vspace{4pt}
\begin{lstlisting}[style=promptstyle, caption={Prompt template for extracting the overall stance toward the proposal and aspects mentioned in an individual free-text stakeholder argument. Placeholders in braces ``\textbf{\{\}}'' are replaced with the central proposal question (\texttt{topic\_name}) and proposal context (\texttt{topic\_description}) as defined in Table~\ref{tab:proposal}, as well as a single free-text stakeholder argument (\texttt{raw\_argument}).}, label={lst:raw_argument_analysis_prompt}]
TOPIC (DECISION OPTION)
{topic_name}
TOPIC DESCRIPTION
{topic_description}
RAW ARGUMENT
{raw_argument}
---
Analyze the raw argument above and extract structured information according to the following instructions.

INSTRUCTIONS
1. Identify whether the decision option is explicitly addressed in the argument.
2. If the decision option is addressed, extract:
  - the stance expressed toward that option:
     "pro", "con", "neutral", or "unknown"
3. Identify all aspects or concerns explicitly mentioned in the argument
   (e.g., cost, feasibility, safety, ethics, usability).
4. For each aspect mentioned, extract:
- a summary that covers the full meaning of the aspect as described in the argument
  - the stance expressed toward that aspect:
     "pro", "con", "neutral", or "unknown"
5. Do not infer options, aspects, or stances that are not clearly expressed.
6. If no options or no aspects are mentioned, return empty lists for them.

CONSTRAINTS
- Separate mentioned aspects into atomic concerns. For example, operational efficiency, employee well-being, and planning should be separate aspects even if they are logically linked in the argument. Avoid redundancy or exact duplicates.
- Make sure that each aspect summary is understandable without additional context and includes the specific opinion provided.
- Use the provided decision option as summary in the mentioned options.
- Do not quote the original argument.
\end{lstlisting}

\clearpage

\begin{lstlisting}[style=promptstyle, caption={Prompt template to incrementally evolve the aspect taxonomy by matching an extracted aspect from a new argument to an existing aspect or adding a new aspect entry. Placeholders in braces ``\textbf{\{\}}'' are replaced with the central proposal question (\texttt{topic\_name}) and proposal context (\texttt{topic\_description}) as defined in Table~\ref{tab:proposal}, the currently existing taxonomy aspects (\texttt{existing\_aspects}), and the new aspect to consider in the taxonomy (\texttt{mentioned\_aspect}).}, label={lst:argument_aspect_mapping_prompt}]
TOPIC
{topic_name}
TOPIC DESCRIPTION
{topic_description}
EXISTING ASPECTS
{existing_aspects}
MENTIONED ASPECT SUMMARY (to classify)
'{mentioned_aspect}'
---
Analyze the mentioned aspect above and extract structured information according to the following instructions.

INSTRUCTIONS
1. Review if the summary of the mentioned aspect is semantically equivalent to, or a clear synonym/variant of, an existing aspect.
2a. If the mentioned aspect is semantically equivalent to, or a clear synonym/variant of, an existing aspect:
- Select the aspect that matched the mentioned aspect best.
- If the mentioned aspect introduces additional context or reasoning, update the label and explanation of the existing aspect.
- If you update the existing aspect, set the `updated` field to `True`.
- Return the matched aspect.
2b. If the mentioned aspect is not yet represented in the existing aspects:
- Add a new aspect including a concise label and explanation that summarizes its meaning.
- Return the new aspect with `matched_id` set to None.

CONSTRAINTS
- Only add when the mentioned aspect introduces a significantly different consideration. The aim is to enrich the aspect taxonomy with meaningful distinctions while avoiding redundancy.
- Consider meaning, intent, and scope over exact wording.
- Prefer mapping to the most specific existing aspect that fully covers the mentioned aspect.
- Do NOT create duplicates for minor wording differences.
- Do NOT change the id of an existing aspect.
- If multiple existing aspects seem similar, choose the single best match. Do NOT return multiple matches.
- Keep labels short and generic (no marketing/political slogans).
- The description should clearly explain the full meaning of the aspect, reasons why it is supported, and what exactly is discussed about it.
\end{lstlisting}

\vspace{4pt}
\begin{lstlisting}[style=promptstyle, caption={Prompt template for generating a concise, neutral explanation of the overall stance distribution toward the proposal. Placeholders in braces ``\textbf{\{\}}'' are replaced with the central proposal question (\texttt{topic\_name}) and proposal context (\texttt{topic\_description}) as defined in Table~\ref{tab:proposal}, as well as the aggregated stance distribution computed from stakeholder viewpoints.}, label={lst:stance_explanation_prompt}]
TOPIC (DECISION OPTION)
{topic_name}
TOPIC DESCRIPTION
{topic_description}
STANCE DISTRIBUTION
{stance}
---
Write a short, neutral summary that explains the stances of participants regarding the available decision option (solution) of the topic.
The explanation should easily provide a clear overview of the overall stance distribution and diversity of views.

CONSTRAINTS
- Be factual, balanced, and descriptive. Do NOT judge.
- Do NOT repeat the topic description verbatim.
- Prefer plain language and avoid jargon and speculation.
- Do NOT include quotes, attributions, or participant counts.
- Do NOT invent new options beyond the one provided.
\end{lstlisting}

\clearpage

\begin{lstlisting}[style=promptstyle, caption={Prompt template for generating a concise, neutral explanation of aspects with broad agreement across the group. Placeholders in braces ``\textbf{\{\}}'' are replaced with the central proposal question (\texttt{topic\_name}) and proposal context (\texttt{topic\_description}) as defined in Table~\ref{tab:proposal}, as well as the consensus aspects derived from stakeholder viewpoints (\texttt{aspects}).}, label={lst:consensus_explanation_prompt}]
TOPIC
{topic_name}
TOPIC DESCRIPTION
{topic_description}
ASPECTS WITH BROAD AGREEMENT
{aspects}
---
Write a short, neutral summary that summarizes and explains on a high-level where participants broadly agree and how and why these matter for the topic.
The explanation should help to easily understand aspects that have high agreement and do not need much more discussion.

CONSTRAINTS
- Keep it short (2-3 sentences max) and avoid repeating all aspects and focus on the overall perspective.
- Be factual, balanced, and descriptive. Do NOT judge.
- Do NOT repeat the topic description verbatim.
- Reference the aspect labels explicitly where useful, but avoid lists and aim for a cohesive paragraph.
- Prefer plain language and avoid jargon and speculation.
- If aspect explanations are sparse, infer only what is safely implied by the labels.
- Do NOT include quotes, attributions, or participant counts.
- Do NOT invent new aspects beyond those provided.
\end{lstlisting}

\vspace{4pt}
\begin{lstlisting}[style=promptstyle, caption={Prompt template for generating a concise, neutral explanation of polarized or disagreed aspects across the group. Placeholders in braces ``\textbf{\{\}}'' are replaced with the central proposal question (\texttt{topic\_name}) and proposal context (\texttt{topic\_description}) as defined in Table~\ref{tab:proposal}, as well as the disagreement aspects derived from stakeholder viewpoints (\texttt{aspects}).}, label={lst:disagreement_explanation_prompt}]
TOPIC
{topic_name}
TOPIC DESCRIPTION
{topic_description}
ASPECTS WITH DISAGREEMENT
{aspects}
---
Write a short, neutral summary that summarizes and explains on a high-level degree where the opinions of participants are polarized (strongly opposed) or in general disagreement, and how and why these matter for the topic.
The explanation should help to easily understand aspects with differing opinions that require substantial effort or reconsideration.

CONSTRAINTS
- Keep it short (2-3 sentences max) and avoid repeating all aspects and focus on the overall perspective.
- Be factual, balanced, and descriptive. Do NOT judge.
- Do NOT repeat the topic description verbatim.
- Reference the aspect labels explicitly where useful, but avoid lists and aim for a cohesive paragraph.
- Prefer plain language and avoid jargon and speculation.
- If aspect explanations are sparse, infer only what is safely implied by the labels.
- Do NOT include quotes, attributions, or participant counts.
- Do NOT invent new aspects beyond those provided.
\end{lstlisting}

\vspace{4pt}
\begin{lstlisting}[style=promptstyle, caption={Prompt template for generating a concise, neutral explanation of minority concerns mentioned by a smaller subset of participants. Placeholders in braces ``\textbf{\{\}}'' are replaced with the central proposal question (\texttt{topic\_name}) and proposal context (\texttt{topic\_description}) as defined in Table~\ref{tab:proposal}, as well as the minority aspects derived from stakeholder viewpoints (\texttt{aspects}).}, label={lst:minority_explanation_prompt}]
TOPIC
{topic_name}
TOPIC DESCRIPTION
{topic_description}
MINORITY PERSPECTIVES (aspects considered by minorities in the group)
{aspects}
---
Write a short, neutral summary that summarizes and explains aspects that are only considered by a minority of participants on a high-level and how and why these areas matter for the topic.
The explanation should help to not overlook important concerns.

CONSTRAINTS
- Keep it short (2-3 sentences max) and avoid repeating all aspects and focus on the overall perspective.
- Be factual, balanced, and descriptive. Do NOT judge.
- Do NOT repeat the topic description verbatim.
- Reference the aspect labels explicitly where useful, but avoid lists and aim for a cohesive paragraph.
- Prefer plain language and avoid jargon and speculation.
- If aspect explanations are sparse, infer only what is safely implied by the labels.
- Do NOT include quotes, attributions, or participant counts.
- Do NOT invent new aspects beyond those provided.
\end{lstlisting}

\clearpage

\begin{lstlisting}[style=promptstyle, caption={Prompt template for generating the plain-language narrative viewpoint summary in the user-study baseline condition. Placeholders in braces ``\textbf{\{\}}'' are replaced with the central proposal question (\texttt{central question}) and proposal context (\texttt{proposal\_context}) as defined in Table~\ref{tab:proposal}, as well as the randomly ordered list of stakeholder viewpoints from the dataset (\texttt{arguments}) as defined in Section~\ref{ssec:dataset}.}, label={lst:baseline_prompt}]
You are a neutral and objective data analyst.
Your task is to summarize the viewpoints on a decision topic using plain language that anyone can understand immediately, while keeping an objective and neutral tone.

### INPUT DATA
- Scenario Question: {central question}
- Proposal Description: {proposal_context}
- Viewpoints List: {arguments}

### INSTRUCTIONS & CONSTRAINTS
1. **Focus:** Cover only the viewpoints (agreements, disagreements, and neutral nuances). Do NOT spend any sentences explaining or introducing the background proposal itself.
2. **Overall Stance First:** The summary MUST start by clearly stating the overall stance distribution (e.g., whether the majority is supportive, split, or opposed).
3. **Tone & Plain Language:**
  - **Neutral:** Objective, balanced, and fair.
  - **Simple Vocabulary:** Use plain, everyday terms. Avoid jargon, heavy academic phrasing, or unnecessarily fancy words.
4. **Length Limit:** The summary must be **strictly 5 sentences or fewer**.
5. **Narrative Flow:**
  - **Stance:** State the general sentiment distribution towards the proposal.
  - **Agreement:** Summarize and explain aspects that both sides actually agree on.
  - **Disagreement:** Summarize and explain the conflicting viewpoints.
  - **Further:** Summarize and explain further aspects that are not covered by the previous sections.

### OUTPUT FORMAT
Provide ONLY the final clear, neutral summary paragraph. Do not include headings, bullet points, intro text, or meta-commentary.
\end{lstlisting}

\subsection{Survey Instructions and Questions}\label{app:survey}

Participants were randomly assigned to one of two topic proposal variants (see Table~\ref{tab:proposal}) and received identical task instructions that explained the study setting and asked them to review the group opinions while taking the role of a decision-maker. These instructions are shown in Listing~\ref{lst:survey_instructions}. After this introduction, participants answered comprehension questions (see Table~\ref{tab:comprehension}), followed by questions about the decision they would make and the reasons for it (see Table~\ref{tab:decision}). All answer options were shuffled to consider potential bias.

\vspace{4pt}
\begin{lstlisting}[style=promptstyle, caption={Data protection and contact information have been ommitted in this listing.}, label={lst:survey_instructions}]
# Study Description
Thank you for participating in this study. In this research, we are investigating how people process, evaluate, and combine different viewpoints when making decisions about proposed changes to topics relevant for larger groups of people.

In this study, a viewpoint is one person's opinion or perspective, including their reasons and concerns. You will be asked to review feedback based on 30 viewpoints regarding a proposed change and then complete a few brief tasks to evaluate your understanding and recommendation towards the proposal.

Your participation is entirely voluntary. Completing the survey takes approximately 15 minutes. We recommend doing the study on a desktop computer (not a mobile device) for optimal performance.

# Task Overview & Briefing
## Your Task
Imagine you are a decision-maker who needs to evaluate feedback about a proposed change. Your goal is to review 30 viewpoints and answer related questions.

## Review the Feedback Material
Please click the link below to open the collected viewpoints for this task.
Keep the tab open while you answer the questions in the following steps.
\end{lstlisting}

\begin{table}[h]
\centering
\caption{Comprehension questions across proposal topic variants (see Table~\ref{tab:proposal}). Q1--Q4 were single-choice questions (response options presented in randomized order), while the risk statements in Q5 were rated from 1 (No risk) to 7 (Very high risk).}
\label{tab:comprehension}
\small
\begin{subtable}{\linewidth}
\centering
\caption{P1: Four-day workweek proposal.}
\label{tab:comp_workweek}
\begin{tabular}{@{}cp{\dimexpr0.98\linewidth-2\tabcolsep\relax}@{}}
\toprule
\textbf{ID} & \textbf{Question and response options} \\
\midrule
Q1 & \textbf{Based on the viewpoints you reviewed, what was the overall position regarding the 4-day workweek proposal?} \\
& The majority supported the proposal. \\
& The majority opposed the proposal. \\
& Opinions were more or less evenly split between support and opposition. \\
& The majority was neutral or undecided. \\
& This cannot be derived from the viewpoints. \\
\cmidrule(l){2-2}
Q2 & \textbf{On which point did most people agree, even if they had different overall viewpoints?} \\
& Eliminating workflow inefficiencies is essential to make shorter hours work. \\
& A 4-day workweek helps reduce stress and work pressure. \\
& Customer requests can be answered in time to satisfy their needs. \\
& The pay of part-time workers needs to be adjusted accordingly. \\
& This cannot be derived from the viewpoints. \\
\cmidrule(l){2-2}
Q3 & \textbf{On which point did many people disagree, independent of their overall viewpoints?} \\
& Whether compressing a 5-day workload to 4 days causes stress and affects focused work. \\
& Whether having an extra rest day supports mental recovery and supports employee health. \\
& Whether meetings can be reduced to make work-time reduction feasible. \\
& Whether adequate financial compensation for part-time workers is considered. \\
& This cannot be derived from the viewpoints. \\
\cmidrule(l){2-2}
Q4 & \textbf{Which concern was mentioned by only a small number of people?} \\
& Ensuring fair payment adjustment for part-time employees to avoid financial disadvantages. \\
& Daily workload pressure gets unmanageable by compressing 40 hours into 4 days. \\
& Risk of slower response times to urgent incoming client requests on off-days. \\
& Additional rest days for employees can prevent employee burnout. \\
& This cannot be derived from the viewpoints. \\
\cmidrule(l){2-2}
Q5 & \textbf{Based on the viewpoints you reviewed, please rate the following potential risks if mandatory core working days (Tuesday to Thursday) for meetings are implemented:} \\
& Part-time employees (who work non-core working days) could be excluded from key team meetings and decision-making processes. \\
& Compressing all team synchronization into three days could lead to meeting overload on the core working days. \\
& Processing incoming client requests on Mondays and Fridays is hard as some employees are not available on these days. \\
& The total weekly hours spent in administrative status meetings are increasing across the company. \\
\bottomrule
\end{tabular}
\end{subtable}
\end{table}

\begin{table}[h]\ContinuedFloat
\centering
\caption{Comprehension questions across proposal topic variants (continued)}
\small
\begin{subtable}{\linewidth}
\centering
\caption{P2: City-center traffic ban proposal.}
\label{tab:comp_carban}
\begin{tabular}{@{}cp{\dimexpr0.98\linewidth-2\tabcolsep\relax}@{}}
\toprule
\textbf{ID} & \textbf{Question and response options} \\
\midrule
Q1 & \textbf{Based on the viewpoints you reviewed, what was the overall position regarding the proposal to ban private cars from the city center?} \\
& The majority opposed the proposal. \\
& The majority supported the proposal. \\
& Opinions were more or less evenly split between support and opposition. \\
& The majority was neutral or undecided. \\
& This cannot be derived from the viewpoints. \\
\cmidrule(l){2-2}
Q2 & \textbf{On which point did most people agree, even if they had different overall viewpoints?} \\
& Restricting private cars in the city center improves the safety of pedestrians. \\
& The sales revenue of local businesses will decrease as less customers will visit the city center. \\
& Banning private cars from the city center will increase traffic in surrounding areas. \\
& Exceptions are needed for service providers, e.g., delivery drivers and maintenance workers, to access the city center by car. \\
& This cannot be derived from the viewpoints. \\
\cmidrule(l){2-2}
Q3 & \textbf{On which point did many people disagree, independent of their overall viewpoints?} \\
& Whether banning private cars hurts local business sales. \\
& Whether cleaner air contributes positively to long-term public health in urban areas. \\
& Whether public transportation will be able to handle the increased demand. \\
& Whether night shift workers can safely access their cars when returning late. \\
& This cannot be derived from the viewpoints. \\
\cmidrule(l){2-2}
Q4 & \textbf{Which concern was mentioned by only a small number of people?} \\
& The access for service providers (e.g., plumbers, electricians) who carry heavy tools would be affected by a car ban. \\
& Private car bans negatively impact sales in local stores due to reduced visitor parking. \\
& Public transportation is overcrowded during peak hours in the morning and afternoon. \\
& Residential neighborhoods will face increased traffic and parking chaos. \\
& This cannot be derived from the viewpoints. \\
\cmidrule(l){2-2}
Q5 & \textbf{Based on the viewpoints you reviewed, please rate the following potential risks if the daytime car ban is implemented without expanding public transportation capacity first:} \\
& Displacement of traffic to neighborhood areas could become a permanent issue, because public transportation is overcrowded and cannot serve former drivers. \\
& Employees of local businesses in the city center could arrive late due to delayed and full buses and trams during morning peak hours. \\
& Shoppers could reduce their frequency of city center trips and choose out-of-city malls due to the discomfort of traveling on crowded public transportation. \\
& Late-shift workers living in the city center could face long waiting times due to infrequent or non-existent nighttime transit connections. \\
\bottomrule
\end{tabular}
\end{subtable}
\end{table}

\begin{table}[h]
\centering
\caption{Survey questions about the considered decision and reasons across proposal topic variants (see Table~\ref{tab:proposal}). Participants were asked to select the option that best reflected their overall assessment of the proposal.}
\label{tab:decision}
\small
\begin{subtable}{\linewidth}
\centering
\caption{P1: Four-day workweek proposal.}
\label{tab:dec_workweek}
\begin{tabular}{@{}lp{\dimexpr0.94\linewidth-2\tabcolsep\relax}@{}}
\toprule
\textbf{ID} & \textbf{Question and response options} \\
\midrule
Decision & \textbf{Based on the viewpoints you reviewed, which decision do you recommend? Select the option that best reflects your overall assessment of the proposal.} \\
& Implement the 4-day workweek immediately for all full-time employees, allowing individual teams to self-manage their schedules. \\
& Launch a 6-month trial period, but only alongside clear guidelines for core meeting days, minimum daily staffing coverage, and fair compensation rules for part-time staff. \\
& Implement the 4-day schedule only for internal, non-customer-facing departments, while keeping standard 5-day schedules for client-facing teams. \\
& Maintain the current 5-day schedule, as the risks to client response times and daily workload compression outweigh potential benefits. \\
& Other option (please specify below) \\
\cmidrule(l){2-2}
Reason & \textbf{Select the reason that best explains your recommended decision. Choose the primary rationale that guided your choice above.} \\
& The proposal is supported by most participants and will naturally improve overall workplace focus, productivity, and employee well-being. \\
& Preventing delays in client response times and avoiding unmanageable daily workload pressure must be the top priority. \\
& It captures the majority interest in shorter hours while actively resolving key trade-offs, including core-day meeting overload, client availability, and part-time employee equity. \\
& It is essential to ensure that small groups (such as part-time employees) are not excluded or financially penalized by schedule changes. \\
& Other primary reason (please specify below) \\
\bottomrule
\end{tabular}
\end{subtable}

\vspace{1em}

\begin{subtable}{\linewidth}
\centering
\caption{P2: City-center traffic ban proposal.}
\label{tab:dec_carban}
\begin{tabular}{@{}lp{\dimexpr0.94\linewidth-2\tabcolsep\relax}@{}}
\toprule
\textbf{ID} & \textbf{Question and response options} \\
\midrule
Decision & \textbf{Based on the viewpoints you reviewed, which decision do you recommend? Select the option that best reflects your overall assessment of the proposal.} \\
& Ban all private cars from entering the city center during daytime hours (8:00 AM -- 7:00 PM) as originally proposed. \\
& Launch a 6-month trial period, but only alongside clear guidelines to permit service worker access during daytime, early morning delivery, and expanded public transportation service. \\
& Restrict private cars only on weekends and major shopping days and keep the access fully open during regular weekday business hours. \\
& Reject the proposal and maintain current car access to protect local business sales, visitor parking, and surrounding neighborhood traffic. \\
& Alternative option (please specify below) \\
\cmidrule(l){2-2}
Reason & \textbf{Select the reason that best explains your recommended decision. Choose the primary rationale that guided your choice above.} \\
& Creating a safe, pedestrian-friendly city center with cleaner air and lower noise pollution outweighs driving convenience. \\
& Protecting local retail shop owners and preventing traffic in surrounding residential streets must be the main priority. \\
& It achieves environmental and pedestrian safety goals while addressing concrete trade-offs, including local shop deliveries and service worker access. \\
& The proposal is supported by most participants, helps avoid potential negative impact on local businesses, and avoids issues with overcrowded public transportation. \\
& Other primary reason (please specify below) \\
\bottomrule
\end{tabular}
\end{subtable}
\end{table}

\end{document}